\pdfoutput=1
\documentclass{article}

\usepackage{microtype}
\usepackage{graphicx}
\usepackage{subcaption}
\usepackage{booktabs}
\usepackage{multirow}
\usepackage{xcolor}
\usepackage{dblfloatfix}
\usepackage{hyperref}
\usepackage{tabularx}

\usepackage[preprint]{icml2027}

\usepackage{amsmath}
\usepackage{amssymb}
\usepackage{mathtools}
\usepackage{amsthm}
\usepackage[capitalize,noabbrev]{cleveref}

\newcommand{\sys}{\textsc{PeakShift}}

\icmltitlerunning{\sys: Proactive Peak-Shaving Scheduling for Concurrent LLM Agents}

\begin{document}

\makeatletter
\newcommand{\settightdisplayskips}{%
  \setlength{\abovedisplayskip}{2pt}%
  \setlength{\belowdisplayskip}{2pt}%
  \setlength{\abovedisplayshortskip}{1pt}%
  \setlength{\belowdisplayshortskip}{1pt}%
}
\g@addto@macro\normalsize{\settightdisplayskips}
\g@addto@macro\@normalsize{\settightdisplayskips}
\g@addto@macro\small{\settightdisplayskips}
\g@addto@macro\footnotesize{\settightdisplayskips}
\renewcommand{\printAffiliationsAndNotice}[1]{\global\icml@noticeprintedtrue%
  \stepcounter{@affiliationcounter}%
  {\let\thefootnote\relax\footnotetext{\hspace*{-\footnotesep}\ificmlshowauthors #1\fi%
      \forloop{@affilnum}{1}{\value{@affilnum} < \value{@affiliationcounter}}{%
        \textsuperscript{\arabic{@affilnum}}\ifcsname @affilname\the@affilnum\endcsname%
          \csname @affilname\the@affilnum\endcsname%
        \else
          {\bf AUTHORERR: Missing \textbackslash{}icmlaffiliation.}%
        \fi
      }.%
      \ifdefined\icmlcorrespondingauthor@text
         { }Correspondence to: \icmlcorrespondingauthor@text.%
      \else
        {\bf AUTHORERR: Missing \textbackslash{}icmlcorrespondingauthor.}%
      \fi
    }%
  }%
}
\makeatother
\settightdisplayskips
\captionsetup[sub]{skip=1pt}
\setlength{\abovecaptionskip}{3pt}
\setlength{\belowcaptionskip}{1pt}
\setlength{\textfloatsep}{6pt plus 1pt minus 1.5pt}
\setlength{\dbltextfloatsep}{7pt plus 1pt minus 1.5pt}
\setlength{\floatsep}{5pt plus 1pt minus 1.5pt}
\setlength{\dblfloatsep}{6pt plus 1pt minus 1.5pt}
\setlength{\intextsep}{6pt plus 1pt minus 1.5pt}

\twocolumn[
  \icmltitle{\sys: Proactive Peak-Shaving Scheduling for Concurrent LLM Agents}

  \begin{icmlauthorlist}
    \icmlauthor{Zeyu Zhu}{hkust}
    \icmlauthor{Yi Sun}{hkust}
    \icmlauthor{Jun Xia}{hkust}
    \icmlauthor{Ceyu Xu}{hkust}
    \icmlauthor{Yuan Xie}{hkust}
  \end{icmlauthorlist}

  \icmlaffiliation{hkust}{Department of Electronic and Computer Engineering, The Hong Kong University of Science and Technology, Hong Kong SAR, China}
  \icmlcorrespondingauthor{Zeyu Zhu}{eezeyuzhux@ust.hk}

  \icmlkeywords{LLM Agents, Memory Scheduling, Peak Shaving, Systems for ML}

  \vskip 0.16in
]

\printAffiliationsAndNotice{}

\begin{abstract}
Large-scale evaluation and reinforcement learning increasingly
require serving hundreds of large language model (LLM) agents
on a single host.
Overlapping memory bursts during tool execution can produce
substantial peaks, forcing hosts to reserve excessive memory
to prevent out-of-memory (OOM) failures and limiting concurrency.
We identify the \emph{temporal mismatch} between
scheduling decisions and actual memory demand, which may suspend tools \emph{too late} to prevent
peak overlap or reserve memory \emph{for too long}, unnecessarily
increasing user-perceived latency.
To address this mismatch, we propose \sys{}, a proactive scheduling
framework that reduces peak host memory demand through
prediction-guided admission control with runtime feedback.
A lightweight model predicts the distribution of peak memory demand,
enabling an adaptive scheduler to intervene before substantial
memory allocation occurs.
By continuously refining reservations based on runtime observations,
the scheduler employs elastic memory reservations, mitigating peak
overlap while avoiding unnecessary delays.
Across LLM agents powered by Qwen3-30B and DeepSeek-V4.1-flash,
\sys{} reduces peak memory consumption by $24.6\%$ on average
relative to unscheduled execution, with only $3.3\%$ average
P90 latency overhead.
Under fixed memory budgets, \sys{} increases OOM-free serving
capacity by up to $82.4\%$.
\end{abstract}

\section{Introduction}
\label{sec:intro}

Large-scale agent evaluation and reinforcement learning rollouts
increasingly require colocating hundreds of large language model
(LLM) agents on a single physical host~\cite{xiao2026arltangram,zou2026toolsched}.
Each agent alternates between remote LLM inference and local tool
execution within an isolated environment~\cite{yao2023react,yang2024sweagent}.
While remote inference incurs little additional host memory demand,
tool execution can trigger substantial yet short-lived memory bursts.
Under high concurrency, these bursts can overlap across agents,
making host memory capacity a critical bottleneck.

\begin{figure*}[t]
  \centering
  \begin{subfigure}[b]{0.49\textwidth}
    \centering
    \includegraphics[width=0.98\linewidth]{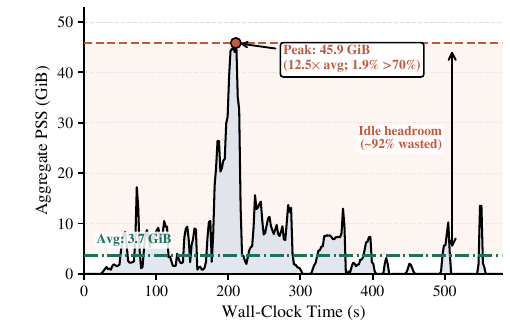}
    \vspace{-2pt}
    \caption{Aggregate memory demand of $128$ concurrent agents.}
    \label{fig:mot_a}
  \end{subfigure}\hfill
  \begin{subfigure}[b]{0.49\textwidth}
    \centering
    \includegraphics[width=0.98\linewidth]{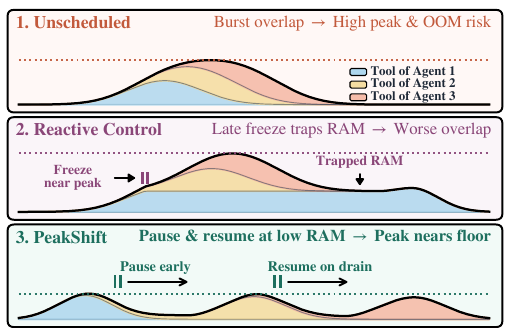}
    \vspace{-2pt}
    \caption{Core insight: proactive pause-and-resume peak shifting.}
    \label{fig:mot_b}
  \end{subfigure}
  \caption{%
    Motivation and core insight. (a) Real $128$-agent wave from
    SWE-bench Pro, measuring total Execution-Process Proportional Set
    Size (PSS)—private plus proportionally shared physical RAM of active tool processes.
    (b) Reactive suspension can prolong memory residency, whereas
\sys{} proactively separates memory bursts across agents.
  }
  \label{fig:motivation}
\end{figure*}

As shown in \cref{fig:mot_a}, the aggregate memory footprint of
tool processes across $128$ concurrent agents averages only
$3.7\,\mathrm{GiB}$ but peaks at $45.9\,\mathrm{GiB}$, approximately
$12.5\times$ the average.
Despite its magnitude, memory demand exceeds $70\%$ of this peak
for less than $2\%$ of the execution time.
Provisioning sufficient memory to prevent out-of-memory (OOM)
failures during these brief peaks leaves approximately $92\%$
of the reserved capacity unused on average, severely limiting
the number of agents a host can serve concurrently.

For independent agents, many tool calls can be deferred or paused
without altering their outputs or the agents' reasoning
trajectories~\cite{zou2026toolsched}.
This flexibility creates an opportunity to reduce aggregate memory
peaks by staggering memory-intensive operations across agents.
However, exploiting this flexibility requires addressing a fundamental
\emph{temporal mismatch} between scheduling decisions and actual
memory demand.
As illustrated in \cref{fig:mot_b}, reactive freezing mechanisms
such as those employed by AgentCgroup~\cite{zheng2026agentcgroup}
can intervene \emph{too late}.
Suspending a tool near its memory peak leaves its allocated memory
resident, potentially prolonging its overlap with subsequent bursts
and exacerbating memory contention.
Effective peak reduction therefore requires anticipating memory
bursts before substantial allocation occurs.

Yet even perfect prediction of peak memory demand cannot fully
resolve this mismatch, as the timing and duration of memory bursts
remain unknown.
Since a burst may occupy only a small fraction of a tool's execution,
reserving peak memory throughout the entire invocation~\cite{zou2026toolsched}
can restrict concurrency \emph{for too long}, delaying other agents
even after the burst subsides.
Such delays can accumulate across successive tool calls,
substantially increasing user-perceived latency.
The challenge thus lies in \emph{anticipating memory bursts early
enough to mitigate their overlap while avoiding prolonged
reservations that unnecessarily restrict concurrency}.

To address this challenge, we propose \sys{}, a proactive scheduling
framework that reduces peak host memory to serve more agents
concurrently under a fixed memory budget.
Before each tool invocation, \sys{} uses historical measurements
and the agent's current context to predict the distribution of
peak memory demand and derive an initial memory reservation.
The scheduler uses these reservations and current memory footprints
to decide which calls can proceed. During execution, \sys{} revises each reservation as memory demand
changes, allowing the scheduler to reassess admission decisions.

Our main contributions are as follows:
\vspace{-0.4cm}
\begin{itemize}
  \setlength{\itemsep}{1pt}
  \setlength{\parskip}{4pt}
  \setlength{\topsep}{1pt}
  \item \textbf{Distributional Peak Memory Prediction.}
  We formulate peak memory prediction as ordinal regression.
  We use conditional probabilities to enforce monotonicity across
  memory thresholds and derive each tool's initial reservation
  from the resulting exceedance probabilities.
  \item \textbf{Proactive Memory Peak Shifting.}
  We design a peak-aware adaptive scheduler that defers eligible
  calls only when their memory footprints are small and substantial
  growth is expected. It admits waiting calls based on their
  incremental memory demand while bounding each agent's cumulative
  suspension time.
  \item \textbf{Fine-Grained Runtime Adaptation.}
We dynamically adjust the size and duration of memory reservations
based on observed memory usage, accommodating unexpected bursts
while releasing reserved capacity as demand subsides.
\end{itemize}
\vspace{-0.4cm}
Across various workload configurations, \sys{} achieves $3.8\times$
the average peak memory reduction of ToolSched while incurring
substantially lower P90 latency overhead ($3.3\%$ vs.\
$12.0\%$). Under fixed memory budgets, \sys{} increases
the maximum number of concurrently served agents without OOM
failures by up to $82.4\%$.

\section{Background and Related Work}
\label{sec:background}

\subsection{Agent Execution Flow and Memory Behavior}
\label{sec:bg_exec}

\begin{figure}[!t]
  \centering
  \includegraphics[width=0.96\columnwidth]{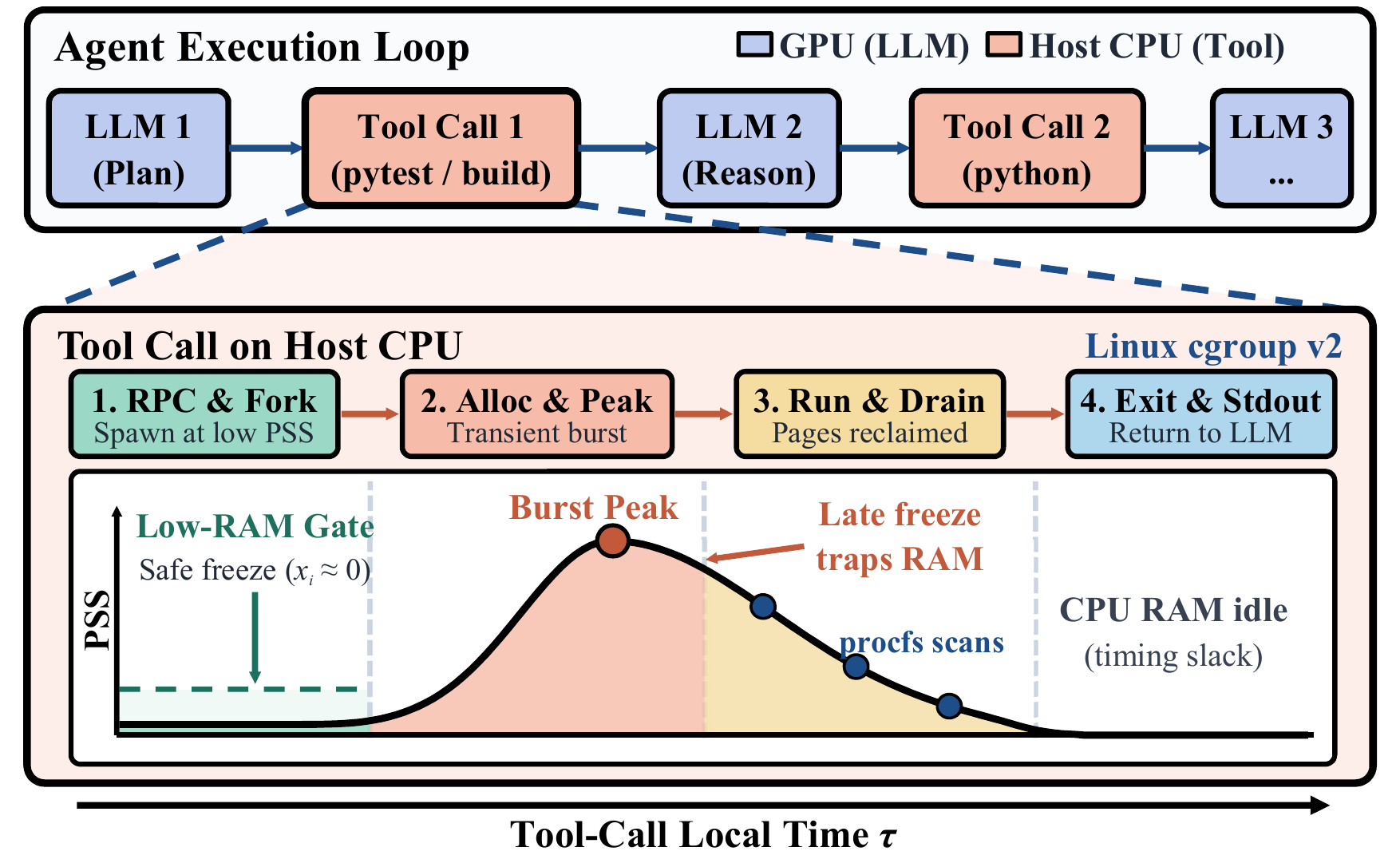}
  \vspace{-2pt}
  \caption{%
    Agent execution flow (top) and the corresponding memory dynamics
    within a single tool invocation (bottom).
  }
  \label{fig:bg_exec}
\end{figure}

As shown in \cref{fig:bg_exec}, an LLM agent alternates between remote
inference on GPU servers and local tool execution within an isolated
container (sandbox) on a shared CPU host~\cite{yao2023react,yang2024sweagent}.
During remote inference, host memory demand attributable to tool
execution typically remains near zero.
Upon receiving a command via a remote procedure call (RPC), the host
launches the corresponding tool processes.
Their memory footprint typically remains small during initialization
before rising sharply as computation begins.
The resulting memory burst subsides as allocated memory is released,
and the tool output is returned to the LLM for subsequent reasoning.

To isolate the memory demand of tool execution from background
container services, we define \emph{Execution-Process PSS} as the
aggregate Proportional Set Size (PSS) of active tool processes,
accounting for private memory and each process's proportional share
of shared physical pages~\cite{linux_proc}.
To suspend and resume tool execution without losing program state,
the host can use \texttt{cgroup.freeze}~\cite{linux_cgroupv2} or send
\texttt{SIGSTOP} and \texttt{SIGCONT} to the corresponding process group.
However, suspending execution does not release resident memory.
Consequently, pausing a tool near its peak can prolong memory
residency and increase the overlap with subsequent bursts.
Intervening while its memory footprint remains small allows the
scheduler to shift the upcoming burst without retaining substantial
memory during suspension.

\subsection{Memory Management for LLM Agents}
\label{sec:bg_mem}

Memory management has been extensively studied in cluster
scheduling~\cite{verma2015borg,cortez2017resourcecentral,rzadca2020autopilot}
and serverless computing~\cite{cao2025leopard,sinha2025alap}.
These approaches typically exploit historical resource usage to
estimate future demand for recurring workloads~\cite{shahrad2020serverless}.
Memory offloading~\cite{weiner2022tmo} offers a complementary approach
by reclaiming capacity from infrequently accessed pages.
Recent advances in agent infrastructure have also improved GPU KV-cache
management~\cite{li2025continuum} and CPU allocation for RL
rollouts~\cite{xiao2026arltangram}, with additional efforts targeting
efficient sandbox initialization~\cite{wu2026crab}.

Two recent systems directly address host memory contention in agent
serving.
\textbf{AgentCgroup}~\cite{zheng2026agentcgroup} enforces per-tool
resource limits through kernel-level throttling and freezing.
Such intervention can occur \textbf{too late}, as suspending a tool
after substantial allocation can prolong memory residency and
exacerbate contention.
\textbf{ToolSched}~\cite{zou2026toolsched} schedules tool calls based
on calibrated agent declarations, whose raw estimates are often
inaccurate, as demonstrated in our evaluation.
More critically, ToolSched can reserve memory for \textbf{too long}
by maintaining peak reservations throughout each invocation, restricting
concurrent execution and increasing user-perceived latency.

\sys{} addresses the underlying \textbf{temporal mismatch} between
scheduling decisions and actual memory demand by proactively coordinating
memory bursts across agents.
Specifically, \sys{} anticipates memory-intensive operations before
substantial allocation occurs and continuously adapts memory reservations
to evolving demand during execution.
This enables concurrent tool execution even when the sum of individual
peak memory demands exceeds the available host memory budget.

\section{Method: The \sys{} Framework}
\label{sec:method}

\begin{figure*}[t]
  \centering
  \includegraphics[width=0.98\textwidth]{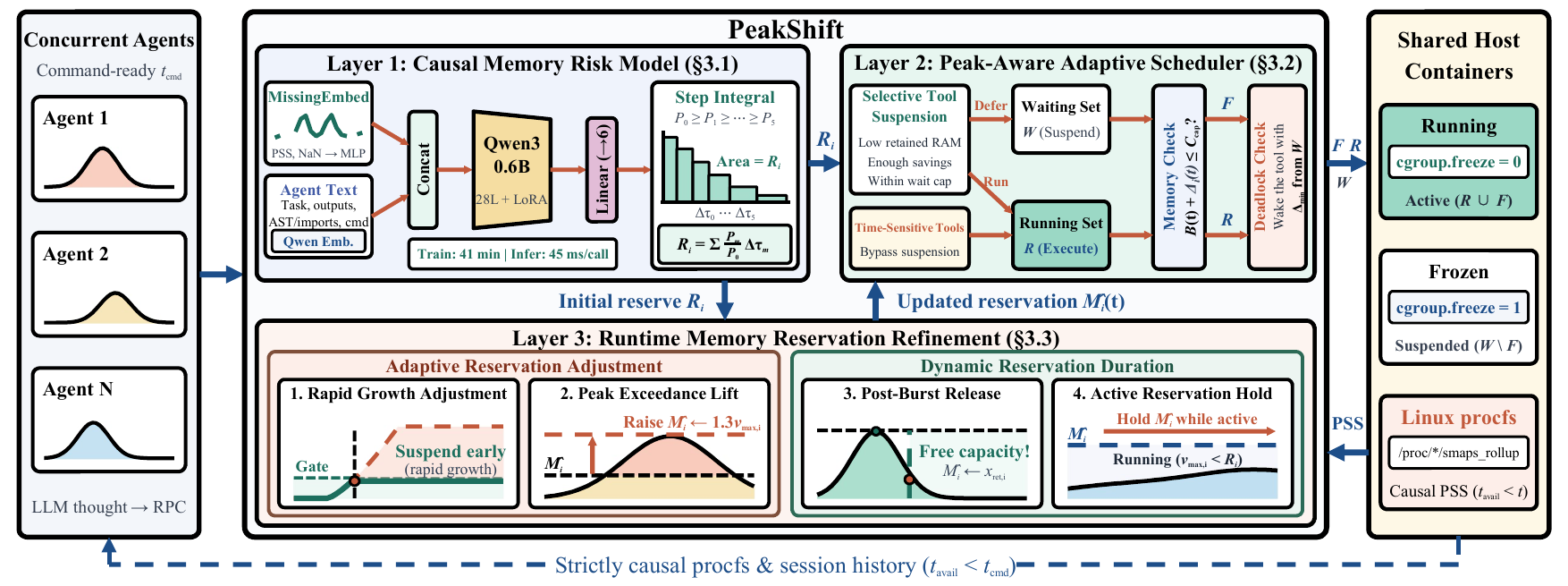}
  \vspace{-1pt}
  \caption{%
    Overview of the three-layer \sys{} architecture: Layer~1 causal risk model, Layer~2
    peak-aware adaptive scheduler, and Layer~3 runtime reservation refinement (blue:
    cross-module flow; terracotta: internal operations).
  }
  \label{fig:arch}
\end{figure*}

\textbf{Overview.}
As illustrated in \cref{fig:arch}, \sys{} coordinates tool execution
across $N$ concurrent agents to stagger memory bursts.
When an agent issues a shell command at $t_{\mathrm{cmd}}$, Layer~1
uses historical memory measurements and agent context to predict
the peak memory distribution and derive an initial reservation $R_i$.
Based on these reservations and observed memory footprints, Layer~2
selectively defers tool calls at low memory occupancy to mitigate
peak overlap under a memory budget $C_{\mathrm{cap}}$.
During execution, Layer~3 dynamically adjusts the size and duration
of each reservation based on observed memory usage.
This feedback enables Layer~2 to anticipate unexpected bursts and
admit waiting calls as memory demand subsides, without waiting for
running tools to complete.

\subsection{Layer 1: Causal Memory Risk Model}
\label{sec:method_l1}

At $t_{\mathrm{cmd}}$, Layer~1 predicts the distribution of peak memory
demand using only previously available information.
As illustrated in \cref{fig:arch}, a LoRA-adapted Qwen3-0.6B
backbone~\cite{yang2025qwen3,hu2022lora} jointly processes separately
encoded historical measurements and agent context to estimate
exceedance probabilities, from which Layer~1 derives the initial
memory reservation $R_i$ for subsequent scheduling.

\begin{table}[!t]
  \caption{%
    Causal multimodal input components fed into Layer~1 at $t_{\mathrm{cmd}}$ (more details are shown
    in Appendix~\ref{app:input_features}).
  }
  \label{tab:l1_features}
  \vskip 0.01in
  \centering
  \renewcommand{\arraystretch}{0.95}
  \resizebox{\columnwidth}{!}{%
  \begin{tabular}{@{}llll@{}}
    \toprule
    Modality & Feature Group & Causal Information ($t < t_{\mathrm{cmd}}$) & Encoder (Tokens) \\
    \midrule
    \multirow{3}{*}{Numeric} & PSS sequence & Recent scans, timestamps, gaps, delays & \texttt{MissingEmbed} ($128$) \\
     & Session stats & Recent PSS stats; prior tool peak/count & \texttt{MissingEmbed} ($1$) \\
     & Runtime \& FS & Process tree, workspace \& file sizes & \texttt{MissingEmbed} ($1$) \\
    \midrule
    \multirow{2}{*}{Text} & Agent context & Task, prior peaks, files, imports, logs & Frozen Emb. ($\le 1280$) \\
     & Pending cmd & Full shell command (protected quota) & Frozen Emb. ($\ge 512$) \\
    \bottomrule
  \end{tabular}}
\end{table}

\textbf{Multimodal Causal Feature Construction and Missing-Aware Encoding.}
Layer~1 constructs two types of input features, as summarized in
\cref{tab:l1_features}. The numerical features capture historical runtime
measurements, including PSS sequences from previous tool executions.
The textual features provide the agent's task context, including the
task description and recent tool outputs, together with the pending
shell command.

For the numerical features, directly tokenizing floating-point values
increases sequence length without explicitly preserving numerical
magnitude. Moreover, asynchronous sampling and incomplete execution
history can introduce missing observations that must be distinguished
from measured zeros.
We therefore introduce a lightweight \texttt{MissingEmbedding} module
that represents missing values with learnable parameters and projects
numerical features into $130$ prefix tokens through a small MLP.
We use the backbone's frozen embedding layer to encode the textual features.
Concatenating both representations keeps the total input length below
$2{,}048$ tokens to limit inference overhead.
Appendix~\ref{app:input_features} details the feature construction
and encoding procedures.

\textbf{Monotonic Exceedance Probability Estimation.}
The highly skewed distribution of peak memory demand makes direct
regression particularly challenging for infrequent memory-intensive
tool calls.
We therefore formulate peak memory prediction as an ordinal regression
problem over $M=6$ ordered thresholds
$\boldsymbol{\tau}=(0,16,48,80,128,256)\,\mathrm{MiB}$, selected based on
the training distribution as detailed in Appendix~\ref{app:l1_tiers}.
Given a pending tool call $i$, let $Y_i$ denote its peak
Execution-Process PSS.
We define the events $A_0=\{Y_i>0\}$ and $A_m=\{Y_i\geq\tau_m\}$
for $m=1,\ldots,M-1$, with $P_m=\Pr(A_m)$.

Since reaching a higher threshold implies reaching all preceding
thresholds, we exploit this dependency by modeling conditional
probabilities.
A single linear layer maps the final hidden state $\mathbf{h}_{\mathrm{last}}$
to logits $z_0,\ldots,z_{M-1}$, where $\sigma(z_0)=\Pr(A_0)$ and
$\sigma(z_m)=\Pr(A_m\mid A_{m-1})$ for $m\geq1$.
By the chain rule, the marginal exceedance probability is
$P_m=\Pr(A_0)\prod_{j=1}^{m}\Pr(A_j\mid A_{j-1})
=\prod_{j=0}^{m}\sigma(z_j)$, where $\sigma(\cdot)$ denotes the
sigmoid function.
This formulation guarantees $1>P_0\geq\cdots\geq P_{M-1}>0$ by construction.
We train the model end-to-end on the training set $\mathcal{M}$ using
a weighted ordinal binary cross-entropy loss:%
\begin{equation}
\begin{aligned}
  \mathcal{L}_{\mathrm{ord}}
  &= -\frac{1}{|\mathcal{M}|}
  \sum_{(n,m)\in\mathcal{M}}\bigl[
  w_m y_{n,m}\ln P_{n,m} \\
  &\qquad {}+(1-y_{n,m})\ln(1-P_{n,m})\bigr],
\end{aligned}
\label{eq:single_loss}
\end{equation}%
where $P_{n,m}$ denotes the predicted exceedance probability $P_m$ for
training sample $n$ at threshold $\tau_m$.
A sample is positive ($y_{n,m}=1$) if its observed peak memory demand
exceeds zero for $m=0$ or reaches $\tau_m$ for $m\geq1$, and negative
($y_{n,m}=0$) otherwise.
For example, a tool call with a peak memory demand of $100\,\mathrm{MiB}$
has the label vector $(1,1,1,1,0,0)$.
To mitigate class imbalance at higher memory thresholds, we weight
positive samples by $w_m=\sqrt{N_m^{-}/N_m^{+}}$, where $N_m^{+}$
and $N_m^{-}$ denote the numbers of positive and negative training
samples at threshold $\tau_m$, respectively.

\textbf{Memory Reservation Estimation.}
To determine the initial memory reservation $R_i$ for tool call $i$,
we first assess whether its execution is likely to incur measurable
memory demand.
When $P_0$ falls below a decision threshold $\theta_0=0.73$ calibrated on
the training set, the tool call is predicted to incur no measurable
memory demand, and we therefore set $R_i=0$.
Otherwise, we approximate the expected peak memory demand conditioned
on positive memory usage by integrating the predicted survival
probabilities over the discretized intervals:
\begin{equation}
  R_i = \sum_{m=0}^{M-1}
  \frac{P_m}{P_0}\,\Delta\tau_m,
  \label{eq:expected_load}
\end{equation}
where $\Delta\tau_m=\tau_{m+1}-\tau_m$ denotes the width of each
interval, and $\tau_M=450\,\mathrm{MiB}$ specifies the upper bound
of the final interval.
The resulting $R_i$ serves as the initial memory reservation for
Layer~2 and is subsequently refined by Layer~3 during execution.

\subsection{Layer 2: Peak-Aware Adaptive Scheduler}
\label{sec:method_l2}

Layer~1 estimates the peak memory demand of each tool call but
provides no information about when the peak will occur or how long
it will persist.
Reserving $R_i$ throughout tool execution can therefore unnecessarily
delay other agents even after memory demand subsides.
To stagger memory bursts while avoiding unnecessary delays, we
design a peak-aware adaptive scheduler that coordinates concurrent
tool execution under a soft memory budget $C_{\mathrm{cap}}$.

As summarized in \cref{alg:peakshift}, at each scheduling step $t$,
Layer~2 identifies tool calls eligible for suspension and selectively
admits them based on their memory demand.

\begin{algorithm}[!t]
  \caption{Peak-Aware Adaptive Scheduling in \sys{}}
  \label{alg:peakshift}
  \begin{algorithmic}[1]
    \STATE \textbf{Input:} Active agents $\mathcal{A}$, reservations
    $R_i$, retained memory $x_{\mathrm{ret},i}(t)$, budget $C_{\mathrm{cap}}$.
    \STATE $\mathcal{W},\mathcal{R},\mathcal{F}
    \leftarrow\varnothing$
    \FOR{each $i\in\mathcal{A}$}
      \STATE Update $\hat{M}_i(t)$ using $R_i$ and Layer~3 feedback.
      \STATE $\Delta_i(t)\leftarrow
      \hat{M}_i(t)-x_{\mathrm{ret},i}(t)$
      \IF{$i$ satisfies the low-memory safety gate}
        \STATE $\mathcal{W}\leftarrow\mathcal{W}\cup\{i\}$
      \ELSE
        \STATE $\mathcal{R}\leftarrow
        \mathcal{R}\cup\{i\}$
      \ENDIF
    \ENDFOR
    \STATE Compute $B(t)$ using \cref{eq:baseline_memory}.
    \FOR{each $i\in\mathcal{W}$ in ascending order of $\hat{M}_i(t)$}
      \IF{$B(t)+\Delta_i(t)\leq C_{\mathrm{cap}}$}
        \STATE $\mathcal{F}\leftarrow\mathcal{F}\cup\{i\}$
        \STATE $B(t)\leftarrow B(t)+\Delta_i(t)$
      \ENDIF
    \ENDFOR
    \IF{$\mathcal{R}=\varnothing$ and
    $\mathcal{F}=\varnothing$ and $\mathcal{W}\neq\varnothing$}
      \STATE $\mathcal{F}\leftarrow
      \{\arg\min_{i\in\mathcal{W}}\Delta_i(t)\}$
    \ENDIF
    \STATE Suspend $\mathcal{W}\setminus\mathcal{F}$ and execute
    $\mathcal{R}\cup\mathcal{F}$.
  \end{algorithmic}
  \vspace{-4pt}
\end{algorithm}

\textbf{Selective Tool Suspension.}
Suspending a tool can postpone future memory allocations but cannot
release memory already occupied.
The benefit of suspension therefore depends on both the current
memory footprint and the anticipated memory growth.

Let $x_{\mathrm{ret},i}(t)$ denote the memory retained by tool call $i$
if suspended at time $t$, and $\hat{M}_i(t)$ its predicted memory
demand, initialized from $R_i$ and refined by Layer~3.
The estimated memory savings from suspension are given by
$\Delta_i(t)=\hat{M}_i(t)-x_{\mathrm{ret},i}(t)$.

At each scheduling step $t$, Layer~2 partitions active agents into a
waiting set $\mathcal{W}$ and a running set $\mathcal{R}$.
A deferrable tool call enters $\mathcal{W}$ only if three conditions
are satisfied.
First, $x_{\mathrm{ret},i}(t)\leq\min(24\,\mathrm{MiB},0.5\hat{M}_i(t))$
ensures that suspension occurs at low memory occupancy.
This prevents freezing tools near their memory peaks, which could
otherwise prolong memory residency and create new aggregate peaks.
Second, $\Delta_i(t)\geq8\,\mathrm{MiB}$ ensures sufficient potential
for peak reduction.
Finally, the cumulative suspension time $D_i(t)$ must remain below
$T_{\mathrm{hold}}^{(i)}$, the maximum scheduling delay permitted
for agent $i$ over its entire execution. All calls outside $\mathcal{W}$ enter the running set
$\mathcal{R}$ and proceed. 

Even when all three conditions hold, suspending time-sensitive calls
may alter their execution outcomes.
For example, suspending an ongoing network request may cause it to
time out.
Such calls therefore bypass the waiting set and enter
$\mathcal{R}$ directly.
They account for only $2.92\%$ of all tool calls, and their direct
admission has negligible impact on peak reduction, as detailed in
Appendix~\ref{app:time_sensitive}.

\textbf{Peak-Aware Admission.}
The aggregate projected memory demand of running calls in
$\mathcal{R}$, combined with the memory retained by
waiting calls in $\mathcal{W}$, may still fall below the memory
budget $C_{\mathrm{cap}}$.

To exploit this remaining capacity for higher throughput and lower
latency, Layer~2 selectively admits waiting calls based on their
incremental memory demand.
Specifically, the initial aggregate memory reservation is
\begin{equation}
  B(t)=
  \sum_{i\in\mathcal{R}}\hat{M}_i(t)
  +\sum_{k\in\mathcal{W}}x_{\mathrm{ret},k}(t).
  \label{eq:baseline_memory}
\end{equation}
Since $B(t)$ already accounts for the retained memory of each
candidate, admitting tool call $i$ increases the aggregate reservation
by only $\Delta_i(t)$.

To accommodate more concurrent calls within the memory budget,
Layer~2 examines candidates in ascending order of their
memory demand $\hat{M}_i(t)$.
If $B(t)+\Delta_i(t)\leq C_{\mathrm{cap}}$, the scheduler adds call $i$
to the admission set $\mathcal{F}$ and updates
$B(t)\leftarrow B(t)+\Delta_i(t)$ before evaluating the next candidate.
After all calls in $\mathcal{W}$ have been examined, calls in $\mathcal{W}\setminus\mathcal{F}$
remain suspended until the next scheduling step.

By incorporating Layer~3's dynamic adjustments to each tool's memory
reservation $\hat{M}_i(t)$ based on observed memory dynamics, Layer~2 adapts admission decisions to
runtime memory demand, mitigating peak overlap while avoiding
unnecessary delays for waiting agents.

\textbf{Progress Guarantee.}
Strict enforcement of the memory budget can prevent all agents from
making progress when every waiting call exceeds the available capacity.
To prevent scheduling deadlock, whenever both
$\mathcal{R}$ and $\mathcal{F}$ are empty while
$\mathcal{W}$ is nonempty, the scheduler admits the candidate with
the smallest incremental memory demand,
$i^\star=\arg\min_{i\in\mathcal{W}}\Delta_i(t)$.
This guarantees forward progress while minimizing the immediate
increase in memory demand.

\subsection{Layer 3: Runtime Memory Reservation Refinement}
\label{sec:method_l3}

The initial reservation $R_i$ may underestimate a tool's peak
memory demand or remain unnecessarily high after its burst subsides.
Layer~3 therefore dynamically adjusts both the size and duration
of memory reservations throughout tool execution.

Layers~2 and~3 share a control interval of $0.25\,\mathrm{s}$.
At each step $t$, Layer~3 uses the latest available PSS measurements
collected asynchronously through \texttt{/proc/<pid>/smaps\_rollup}
to track the current memory footprint $x_{\mathrm{ret},i}(t)$ and
the peak PSS observed so far, $v_{\max,i}(t)$.
It refines $\hat{M}_i(t)$ to guide subsequent admission decisions
in Layer~2 without additional model inference.

\textbf{Adaptive Reservation Adjustment.}
During early execution, rapid memory growth can indicate an
upcoming burst underestimated by Layer~1.
Under memory contention, \emph{Rapid Growth Adjustment} increases
the reservation of an initially lightweight call based on its
observed growth rate while its memory usage remains low, enabling
Layer~2 to suspend it before substantial allocation.
During an active memory burst, \emph{Peak Exceedance Lift} raises
the reservation to $1.3\,v_{\max,i}(t)$ whenever the observed
peak $v_{\max,i}(t)$ exceeds the current reservation $\hat{M}_i(t)$.
The scaling factor is determined empirically on the training set.
This adjustment restricts further admissions while allowing
the running tool to proceed.                                                                                                                                                                                                                           
                                                                                                                                                                                                                                                                
\textbf{Dynamic Reservation Duration.}
A tool's memory-intensive phase may end well before its execution
completes.
Once the observed peak reaches $R_i$ and current memory usage
falls to at most $20\%$ of $v_{\max,i}(t)$, \emph{Post-Burst Release}
adjusts $\hat{M}_i(t)$ to the current memory footprint
$x_{\mathrm{ret},i}(t)$ at each scheduling step, making excess
capacity available to waiting agents.
\emph{Peak Exceedance Lift} remains disabled until memory usage
rises above this threshold again.
Until the release conditions are met or the tool completes,
\emph{Active Reservation Hold} maintains the current reservation
while allowing upward adjustments, preventing premature admissions
that could overlap with delayed or sustained bursts.
Appendix~\ref{app:l3_details} provides the detailed update rules
and parameter settings.

\section{Experiments}
\label{sec:exp}

\begin{figure*}[t]
  \centering
  \includegraphics[width=0.98\textwidth]{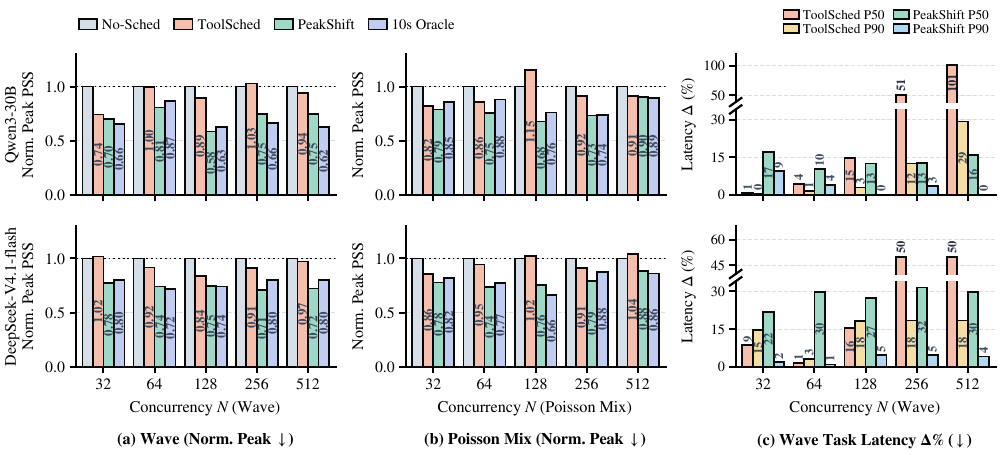}
  \vspace{-2pt}
  \caption{%
    Overall multi-scale comparison on Qwen3-30B (Row~1) and
  DeepSeek-V4.1-flash (Row~2): (a) Synchronized Wave normalized
  peak PSS, (b) Asynchronous Poisson Mix normalized peak PSS,
  and (c) per-task P50/P90 latency increase on Waves for
  ToolSched vs.\ \sys{}.
  We set $C_{\mathrm{cap}}$ to $70\%$ of the corresponding
  No-Sched peak PSS and require \sys{} to satisfy the SLA
  of at most a $5\%$ increase in batch makespan.
  }
  \label{fig:overall}
\end{figure*}

\subsection{Experimental Setup}
\label{sec:exp_setup}

\begin{table}[!t]
  \caption{%
    Seven public agent benchmarks and sampled task counts.
  }
  \label{tab:benchmarks}
  \vskip 0.01in
  \centering
  \small
  \renewcommand{\arraystretch}{0.93}
  \setlength{\tabcolsep}{2pt}
  \begin{tabularx}{\columnwidth}{@{}Xcc@{}}
    \toprule
    Benchmark & Total Tasks & Sampled \\
    \midrule
    SpreadsheetBench~\cite{ma2024spreadsheetbench} & $912$ & $412$ \\
    DSBench~\cite{jing2025dsbench} & $540$ & $253$ \\
    SWE-bench Pro~\cite{deng2025swebenchpro} & $731$ & $162$ \\
    Terminal-Bench-2.0~\cite{merrill2026terminalbench} & $89$ & $75$ \\
    SWE-bench-Verified~\cite{jimenez2024swebench} & $500$ & $50$ \\
    Multi-SWE-bench~\cite{zan2025multiswebench} & $1{,}632$ & $33$ \\
    MLE-bench-Lite~\cite{chan2025mlebench} & $22$ & $15$ \\
    \midrule
    Total & $4{,}426$ & $1{,}000$ \\
    \bottomrule
  \end{tabularx}
\end{table}

\textbf{Agent Framework, Benchmarks, and Trace Collection.}
We build our agent framework on OpenSandbox~\cite{opensandbox2025}
and vLLM~\cite{kwon2023vllm}, using Qwen3-30B~\cite{yang2025qwen3}
and DeepSeek-V4.1-flash as agent backbones.
To train and evaluate the Layer~1 predictor, we sample $1{,}000$ tasks
from seven public benchmarks, as summarized in \cref{tab:benchmarks}.
A host-side profiler records asynchronous \texttt{procfs} memory
measurements with completion timestamps, along with shell commands
and workspace file sizes.
To train and evaluate the causal memory risk model in Layer~1, we
partition the traces collected for each backbone into task-disjoint
training, validation, and test sets containing $700$, $150$, and $150$
traces, respectively, as detailed in Appendix~\ref{app:dataset_split}.
For scheduling evaluation, we independently collect a new set of
execution traces from the same benchmarks.
Unless otherwise specified, all scheduling experiments use
event-driven trace replay that preserves memory sampling delays
and missing observations while accounting for memory retained
during suspension.

\textbf{Baselines and Metrics.}
We compare \sys{} against three baselines using identical execution
traces and arrival schedules.
\textbf{No-Sched} executes each tool call immediately upon arrival,
providing a reference for memory consumption and latency.
\textbf{ToolSched}~\cite{zou2026toolsched} schedules tool calls under
the same memory budget using agent-declared memory estimates.
For DeepSeek waves, we additionally impose a $+50\%$ waiting-time
cap to prevent excessive FIFO queueing, as detailed in
Appendix~\ref{app:toolsched_audit}.
\textbf{10s Oracle} provides a non-causal reference with exact
knowledge of memory usage over the next $10\,\mathrm{s}$ under the
same makespan constraint.
We evaluate each scheduler's ability to reduce aggregate peak memory
and increase OOM-free serving capacity while limiting latency overhead.

\textbf{Arrival Patterns and SLA.}
All primary experiments of \sys{} enforce a service-level agreement (SLA)
that limits the increase in batch makespan to $5\%$ relative to
No-Sched.
We evaluate five concurrency levels
($N\in\{32,64,128,256,512\}$) under two arrival patterns.
In \textbf{Synchronized Wave}, all agents start within a
$3\,\mathrm{s}$ window, reflecting RL rollouts and batch evaluation.
In \textbf{Asynchronous Poisson Mix}, agents arrive according to a
Poisson process with a mean interarrival time of $1\,\mathrm{s}$.

\subsection{Overall Results}
\label{sec:exp_overall}

\begin{figure}[!t]
  \centering
  \includegraphics[width=0.95\columnwidth]{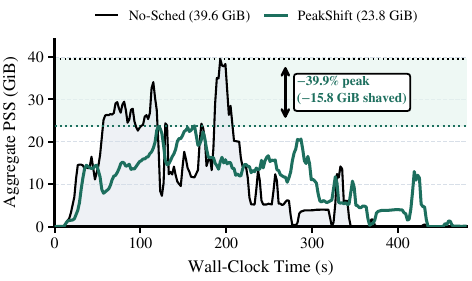}
  \vspace{-2pt}
  \caption{%
    Aggregate Execution-Process PSS during a 
    wave of $512$ agents on tasks excluded from predictor training.
  }
  \label{fig:wave128}
\end{figure}

\textbf{Peak Memory Reduction.}
\sys{} achieves lower peak memory than ToolSched across various
agent backbones and task arrival patterns
(\cref{fig:overall}(a)--(b)).
Compared with No-Sched, \sys{} reduces peak memory by
{24.6\%} on average, $3.8\times$ the mean reduction
achieved by ToolSched ($6.5\%$).
In some configurations, ToolSched increases peak memory above
the unscheduled baseline.
Frequent lightweight commands can cause ToolSched's calibrated
memory estimates to fall substantially below actual demand,
leading to scheduling decisions that exacerbate peak overlap.
\sys{} addresses this problem by estimating memory demand for
each call individually and revising admission decisions as
memory usage changes.
As shown in \cref{fig:wave128}, \sys{} reduces peak memory demand
from $39.6$ to $23.8\,\mathrm{GiB}$ by staggering memory bursts
across $512$ concurrent agents.
\sys{} also achieves a larger mean peak reduction than the 10s
Oracle, such as on DeepSeek-V4.1-flash at $N=64$ of Poisson arrival.
The oracle may concurrently admit slow-starting tools whose
memory peaks overlap beyond its $10\,\mathrm{s}$ lookahead window.
By predicting peak memory demand over the entire tool execution,
\sys{} can anticipate such bursts before they become visible
to the oracle. 

\begin{table}[!t]
  \caption{%
    (a) Number of observed OOM events $N_{\mathrm{oom}}$ during
    a wave of $512$ concurrent agents.
    (b) Maximum OOM-free concurrency under fixed memory budgets.
  }
  \label{tab:oom_packing}
  \vskip 0.01in
  \centering
  \renewcommand{\arraystretch}{0.93}
  \begin{tabular*}{\columnwidth}{@{\extracolsep{\fill}}lcc@{}}
    \toprule
    \multicolumn{3}{@{}l}{\textbf{(a) OOM Elimination ($N=512$)}} \\
    \cmidrule(lr){1-3}
    Limit $C_{\mathrm{hard}}$ &
      No-Sched $N_{\mathrm{oom}}$ &
      \textbf{\sys{}} $N_{\mathrm{oom}}$ \\
    \midrule
    $24.0\,\mathrm{GiB}$ & $86$ & $0$ \\
    $28.0\,\mathrm{GiB}$ & $48$ & $0$ \\
    $32.0\,\mathrm{GiB}$ & $42$ & $0$ \\
    \midrule
    \multicolumn{3}{@{}l}{\textbf{(b) Maximum OOM-Free Concurrency}} \\
    \cmidrule(lr){1-3}
    Budget $B_{\mathrm{mem}}$ &
      No-Sched & \textbf{\sys{} (Gain)} \\
    \midrule
    $16.0\,\mathrm{GiB}$ & $187$ & $341$ ($+82.4\%$) \\
    $24.0\,\mathrm{GiB}$ & $291$ & $517$ ($+77.7\%$) \\
    $32.0\,\mathrm{GiB}$ & $404$ & $692$ ($+71.3\%$) \\
    \bottomrule
  \end{tabular*}
\end{table}

\textbf{P90 Latency Increase.}
We define task latency as the elapsed time from an agent's
arrival to its completion and report the increase in P90 task
latency relative to No-Sched, as shown in \cref{fig:overall}(c).
Across synchronized waves, \sys{} incurs an average P90 latency
increase of only $3.3\%$, compared with $12.0\%$ for ToolSched.
By reserving the predicted peak memory throughout tool execution,
ToolSched delays the release of reserved capacity even after memory
bursts subside, substantially increasing latency for other agents.
\sys{} dynamically adjusts memory reservations based on runtime
observations, allowing waiting calls to proceed as soon as sufficient
capacity becomes available.
Without the waiting-time cap, ToolSched even doubles the batch
makespan on DeepSeek Wave-512, as detailed in
Appendix~\ref{app:toolsched_audit}.

\textbf{OOM Reduction and Serving Capacity.}
To evaluate the impact of peak reduction on OOM failures,
we conduct experiments on a physical host with explicitly
enforced memory limits.
As reported
in \cref{tab:oom_packing}(a), \sys{} eliminates all observed OOM events under
the tested memory limits of $24$--$32\,\mathrm{GiB}$.
This reduction in OOM failures enables higher serving density.
\Cref{tab:oom_packing}(b) shows that \sys{} increases the maximum
number of concurrently served agents without OOM failures by
$71\%$--$82\%$ over No-Sched across memory budgets of
$16$--$32\,\mathrm{GiB}$.

\subsection{Ablation Study}
\label{sec:exp_ablation}

\begin{table}[!t]
  \caption{%
    Layer ablations across eight workloads under the $5\%$ makespan
    SLA. Mix and Wave report mean peak reductions relative to No-Sched
    for $N=16$--$128$ and $N=64$--$512$, respectively.
  }
  \label{tab:ablation}
  \vskip 0.01in
  \centering
  \renewcommand{\arraystretch}{0.93}
  \resizebox{\columnwidth}{!}{%
  \begin{tabular}{@{}lccccc@{}}
    \toprule
    Configuration &
      Mix &
      Wave &
      Overall &
      P90 Latency $\Delta$ & Makespan $\Delta$ (SLA) \\
    \midrule
    No-Sched &
      $0.0\%$ &
      $0.0\%$ & $0.0\%$ & $+0.0\%$ & $+0.0\%$ (Pass) \\
    w/o Layer 1 (Risk Model) &
      $7.1\%$ &
      $0.4\%$ & $3.8\%$ & $+0.0\%$ & $+0.1\%$ (Pass) \\
    w/o Layer 2 (Adaptive Sched.) &
      $24.6\%$ &
      $20.6\%$ &
      $22.6\%$ & $+1.6\%$ & $+0.4\%$ (Pass) \\
    w/o Layer 3 (Refinement) &
      $22.6\%$ &
      $27.8\%$ &
      $25.2\%$ & $+2.4\%$ & $+0.1\%$ (Pass) \\
    \midrule
    \textbf{\sys{}} &
      $28.4\%$ &
      $27.9\%$ &
      $\mathbf{28.2\%}$ & $+1.7\%$ & $+0.6\%$ (Pass) \\
    \bottomrule
  \end{tabular}}
\end{table}

To quantify the contribution of each layer to peak memory reduction,
we conduct an ablation study by removing one layer at a time, as
shown in \cref{tab:ablation}.
Removing Layer~1 causes the largest drop in mean peak reduction,
from $28.2\%$ to $3.8\%$. Without pre-execution memory prediction,
the scheduler cannot anticipate memory-intensive calls and may
miss the opportunity to stagger their bursts before substantial
memory allocation occurs.
Removing Layer~2 lowers peak reduction to $22.6\%$, as the lack of
coordinated admission increases the likelihood of overlapping bursts.
Removing Layer~3 lowers peak reduction to $25.2\%$, since static
reservations cannot adapt to unexpected memory growth or release
excess capacity when bursts subside.
Detailed ablation results for both backbones are provided in
Appendix~\ref{app:ablation_full}.

\subsection{Design Analysis}
\label{sec:exp_analysis}

\begin{figure}[!t]
  \centering
  \includegraphics[width=0.94\columnwidth]{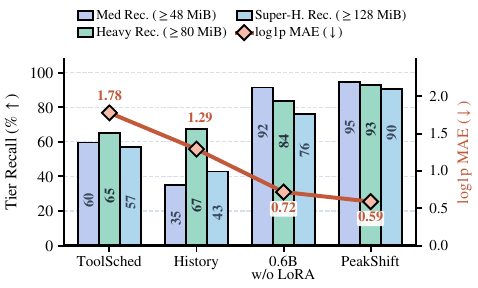}
  \vspace{-2pt}
  \caption{%
  Peak memory prediction accuracy, comparing ToolSched ($30\mathrm{B}$),
  a decaying-history baseline, frozen \texttt{0.6B w/o LoRA}, and \sys{}.
  ``Rec.'' denotes recall.
}
  \label{fig:pred_bar}
\end{figure}

\begin{figure}[!t]
  \centering
  \begin{subfigure}[b]{0.495\columnwidth}
    \centering
    \includegraphics[width=\linewidth]{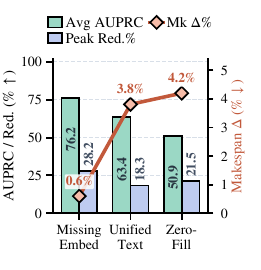}
  \vspace{-0.48cm}
    \caption{Numerical feature encoding}
    \label{fig:an_enc}
  \end{subfigure}\hfill
  \begin{subfigure}[b]{0.495\columnwidth}
    \centering
    \includegraphics[width=\linewidth]{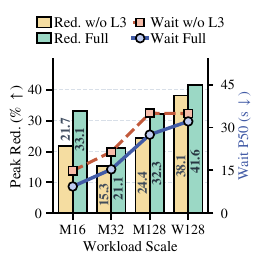}
  \vspace{-0.48cm}
    \caption{Runtime refinement}
    \label{fig:an_kin}
  \end{subfigure}
  \vspace{-1pt}
  \caption{%
  (a) Comparison of numerical feature encodings.
  (b) Impact of runtime reservation refinement.
  ``Red.'' denotes reduction.
}
  \label{fig:analysis_2panel}
\end{figure}

\textbf{Peak Memory Prediction.}
As shown in \cref{fig:pred_bar}, \sys{} achieves substantially
higher recall than both ToolSched and History across memory
thresholds.
ToolSched relies on agent declarations that can substantially
underestimate peak memory demand, while History extrapolates
from past measurements without considering the pending command.
LoRA fine-tuning further improves recall for memory-intensive
calls from $83.7\%$ to $93.0\%$, demonstrating the benefit of
adapting the backbone to memory prediction.
Appendix~\ref{app:history_baseline} provides details of the
History baseline and additional experimental results.

\textbf{Encoding Numerical Measurements.}
As shown in \cref{fig:an_enc}, \texttt{MissingEmbedding} achieves
the highest mean area under the precision--recall curve (AUPRC)
across memory thresholds and improves peak memory reduction by
$9.9$ percentage points over \texttt{UnifiedText}.
Direct numerical encoding preserves magnitude information that
token fragmentation in \texttt{UnifiedText} can distort, while
the validity mask distinguishes missing observations from
measured zeros, which \texttt{Zero-Fill} conflates.

\textbf{Runtime Reservation Refinement.}
To evaluate the benefits of dynamically adjusting memory reservations,
we compare \sys{} with and without Layer~3 across four concurrency levels.
As shown in \cref{fig:an_kin}, Layer~3 improves peak reduction by
up to $11.4$ percentage points and reduces median additional waiting
time by up to $37\%$.
Increasing reservations in response to unexpected memory growth
reduces aggregate peak memory by limiting burst overlap, while
releasing excess reservations as bursts subside reduces latency
overhead by allowing waiting calls to proceed earlier.

\begin{table}[!t]
  \caption{%
    Peak changes and makespan overhead are relative to No-Sched on unseen SWE-Gym.
  }
  \label{tab:unseen_multiscale}
  \vskip 0.01in
  \centering
  \renewcommand{\arraystretch}{0.93}
  \resizebox{\columnwidth}{!}{%
  \begin{tabular}{@{}lcccc@{}}
    \toprule
    Workload &
      No-Sched &
      \sys{} Peak ($\Delta\%$) & Makespan $\Delta$ & 10s Oracle \\
    \midrule
    Wave-16 &
      $3.48\,\mathrm{GiB}$ &
      $1.64\,\mathrm{GiB}$ ($-52.9\%$) & $+3.1\%$ & $-56.7\%$ \\
    Wave-24 &
      $3.85\,\mathrm{GiB}$ &
      $1.49\,\mathrm{GiB}$ ($-61.3\%$) & $+0.1\%$ & $-60.7\%$ \\
    \midrule
    Mix-16 &
      $2.56\,\mathrm{GiB}$ &
      $1.61\,\mathrm{GiB}$ ($-37.0\%$) & $+2.9\%$ & $-63.7\%$ \\
    Mix-24 &
      $3.10\,\mathrm{GiB}$ &
      $1.44\,\mathrm{GiB}$ ($-53.7\%$) & $+2.2\%$ & $-56.1\%$ \\
    \midrule
    \textbf{Mean} &
      --- &
      $\mathbf{-51.3\%}$ ($4/4$ SLA Pass) & $+2.0\%$ & $-59.3\%$ \\
    \bottomrule
  \end{tabular}}
\end{table}

\textbf{Transfer to an Unseen Benchmark.}
To test cross-benchmark generalization, we evaluate \sys{}
without retraining on SWE-Gym, a benchmark excluded from predictor
training. As shown in \cref{tab:unseen_multiscale}, \sys{} reduces
peak memory by $51.3\%$ on average while meeting the $5\%$ makespan
SLA in every case, demonstrating strong generalization across unseen
agent benchmarks and task distributions.

\textbf{Overhead.}
Layer~1 takes $45\,\mathrm{ms}$ per call, accounting for $0.24\%$
of total episode time. It requires $3.5\,\mathrm{GiB}$ of GPU
memory at inference and trains in $41\,\mathrm{min}$ on a single
NVIDIA L20. Layers~2 and~3 require no further model inference
and run in under $1\,\mathrm{ms}$ per step on the CPU.

\section{Conclusion}
\label{sec:conclusion}

We presented \sys{}, a proactive scheduling framework for reducing
peak host memory in LLM agent serving.
A causal risk model anticipates memory demand before tool execution,
enabling the adaptive scheduler to stagger memory bursts through
selective suspension at low memory occupancy.
Runtime refinement dynamically adjusts memory reservations to
accommodate unexpected bursts and release excess capacity as
memory demand subsides.
Extensive experiments across diverse workloads demonstrate that
\sys{} substantially reduces peak memory consumption and increases
agent concurrency under fixed memory budgets while limiting
latency overhead.

\section*{AI Use Statement}

AI tools were used solely to assist with manuscript editing (improving clarity, grammar, and
formatting) and figure plotting. All research ideas, method designs, experimental designs,
and result analyses were conceived and carried out by the human authors, who carefully
reviewed all content and take full responsibility for this paper.

\section*{Impact Statement}

This paper aims to improve host memory efficiency and reliability when running concurrent
LLM agents on shared servers. By reducing aggregate memory peaks and preventing OOM
failures under fixed memory budgets, our method enables higher agent concurrency for
large-scale evaluation, software engineering, and reinforcement learning workloads. We do
not foresee specific negative societal impacts beyond general considerations associated
with deploying autonomous LLM agents.

\bibliography{references}

@article{zou2026toolsched,
  title={{ToolSched}: Resource-Efficient Tool Scheduling for Shared-Host {LLM} Agents},
  author={Zou, Shucheng and Gu, Yuhao and Chen, Long and Zheng, Zhongchun and Xie, BinZe and Zhang, Xianwei},
  journal={arXiv preprint arXiv:2611.05269},
  year={2026}
}

@article{zheng2026agentcgroup,
  title={{AgentCgroup}: Understanding and Controlling {OS} Resources of {AI} Agents},
  author={Zheng, Yusheng and Fan, Jiakun and Fu, Quanzhi and Yang, Yiwei and Zhang, Wei and Quinn, Andi},
  journal={arXiv preprint arXiv:2602.09345},
  year={2026}
}

@inproceedings{yao2023react,
  title={{ReAct}: Synergizing Reasoning and Acting in Language Models},
  author={Yao, Shunyu and Zhao, Jeffrey and Yu, Dian and Du, Nan and Shafran, Izhak and Narasimhan, Karthik and Cao, Yuan},
  booktitle={International Conference on Learning Representations (ICLR)},
  year={2023}
}

@inproceedings{yang2024sweagent,
  title={{SWE-agent}: Agent-Computer Interfaces Enable Automated Software Engineering},
  author={Yang, John and Jimenez, Carlos E. and Wettig, Alexander and Lieret, Kilian and Yao, Shunyu and Narasimhan, Karthik and Press, Ofir},
  booktitle={Advances in Neural Information Processing Systems (NeurIPS)},
  volume={37},
  pages={50528--50652},
  year={2024}
}

@inproceedings{jimenez2024swebench,
  title={{SWE-bench}: Can Language Models Resolve Real-World {GitHub} Issues?},
  author={Jimenez, Carlos E. and Yang, John and Wettig, Alexander and Yao, Shunyu and Pei, Kexin and Press, Ofir and Narasimhan, Karthik},
  booktitle={International Conference on Learning Representations (ICLR)},
  year={2024}
}

@inproceedings{merrill2026terminalbench,
  title={{Terminal-Bench}: Benchmarking Agents on Hard, Realistic Tasks in Command Line Interfaces},
  author={Merrill, Mike A. and Shaw, Alexander Glenn and Carlini, Nicholas and Li, Boxuan and Raj, Harsh and Bercovich, Ivan and Shi, Lin and Shin, Jeong Yeon and Walshe, Thomas and others},
  booktitle={International Conference on Learning Representations (ICLR)},
  year={2026}
}

@inproceedings{jing2025dsbench,
  title={{DSBench}: How Far Are Data Science Agents from Becoming Data Science Experts?},
  author={Jing, Liqiang and Huang, Zhehui and Wang, Xiaoyang and Yao, Wenlin and Yu, Wenhao and Ma, Kaixin and Zhang, Hongming and Du, Xinya and Yu, Dong},
  booktitle={International Conference on Learning Representations (ICLR)},
  year={2025}
}

@inproceedings{ma2024spreadsheetbench,
  title={{SpreadsheetBench}: Towards Challenging Real World Spreadsheet Manipulation},
  author={Ma, Zeyao and Zhang, Bohan and Zhang, Jing and Yu, Jifan and Zhang, Xiaokang and Zhang, Xiaohan and Luo, Sijia and Wang, Xi and Tang, Jie},
  booktitle={Advances in Neural Information Processing Systems (NeurIPS) Datasets and Benchmarks Track},
  year={2024}
}

@inproceedings{deng2025swebenchpro,
  title={{SWE-Bench Pro}: Can {AI} Agents Solve Long-Horizon Software Engineering Tasks?},
  author={Deng, Xiang and Da, Jeff and Pan, Edwin and He, Yannis Yiming and Ide, Charles and Garg, Kanak and Lauffer, Niklas and Park, Andrew and Rane, Chetan and Sampath, Karmini and others},
  booktitle={Proceedings of the 43rd International Conference on Machine Learning (ICML)},
  volume={306},
  pages={23917--23934},
  year={2026}
}

@inproceedings{zan2025multiswebench,
  title={{Multi-SWE-bench}: A Multilingual Benchmark for Issue Resolving},
  author={Zan, Daoguang and Huang, Zhirong and Liu, Wei and Chen, Hanwu and Xin, Shulin and Zhang, Linhao and Liu, Qi and Li, Aoyan and Chen, Lu and Zhong, Xiaojian and others},
  booktitle={Advances in Neural Information Processing Systems (NeurIPS) Datasets and Benchmarks Track},
  volume={38},
  year={2025}
}

@inproceedings{chan2025mlebench,
  title={{MLE-bench}: Evaluating Machine Learning Agents on Machine Learning Engineering},
  author={Chan, Jun Shern and Chowdhury, Neil and Jaffe, Oliver and Aung, James and Sherburn, Dane and Mays, Evan and Starace, Giulio and Liu, Kevin and Maksin, Leon and Patwardhan, Tejal and Weng, Lilian and Madry, Aleksander},
  booktitle={International Conference on Learning Representations (ICLR)},
  year={2025}
}

@inproceedings{kwon2023vllm,
  title={Efficient Memory Management for Large Language Model Serving with {PagedAttention}},
  author={Kwon, Woosuk and Li, Zhuohan and Zhuang, Siyuan and Sheng, Ying and Zheng, Lianmin and Yu, Cody Hao and Gonzalez, Joseph E. and Zhang, Hao and Stoica, Ion},
  booktitle={Proceedings of the 29th Symposium on Operating Systems Principles (SOSP)},
  pages={611--626},
  year={2023}
}

@inproceedings{yu2022orca,
  title={{Orca}: A Distributed Serving System for Transformer-Based Generative Models},
  author={Yu, Gyeong-In and Jeong, Joo Seong and Kim, Geon-Woo and Kim, Soojeong and Chun, Byung-Gon},
  booktitle={16th USENIX Symposium on Operating Systems Design and Implementation (OSDI)},
  pages={521--538},
  year={2022}
}

@misc{opensandbox2025,
  title={{OpenSandbox}: General-Purpose Sandbox Platform for {AI} Applications},
  author={{OpenSandbox Contributors}},
  howpublished={GitHub repository},
  url={https://github.com/opensandbox-group/OpenSandbox},
  note={Version 1.1.1 used in experiments},
  year={2025}
}

@inproceedings{agache2020firecracker,
  title={{Firecracker}: Lightweight Virtualization for Serverless Applications},
  author={Agache, Alexandru and Brooker, Marc and Florescu, Andreea and Iordache, Alexandra and Liguori, Anthony and Neugebauer, Rolf and Piwonka, Phil and Popa, Diana-Maria},
  booktitle={17th USENIX Symposium on Networked Systems Design and Implementation (NSDI)},
  pages={419--434},
  year={2020}
}

@inproceedings{hu2022lora,
  title={{LoRA}: Low-Rank Adaptation of Large Language Models},
  author={Hu, Edward J. and Shen, Yelong and Wallis, Phillip and Allen-Zhu, Zeyuan and Li, Yuanzhi and Wang, Shean and Wang, Lu and Chen, Weizhu},
  booktitle={International Conference on Learning Representations (ICLR)},
  year={2022}
}

@article{yang2025qwen3,
  title={{Qwen3} Technical Report},
  author={Yang, An and Li, Anfeng and Yang, Baosong and Zhang, Beichen and Hui, Binyuan and Zheng, Bo and Yu, Bowen and Gao, Chang and Huang, Chengen and Lv, Chenxu and others},
  journal={arXiv preprint arXiv:2505.09388},
  year={2025}
}

@inproceedings{loshchilov2019adamw,
  title={Decoupled Weight Decay Regularization},
  author={Loshchilov, Ilya and Hutter, Frank},
  booktitle={International Conference on Learning Representations (ICLR)},
  year={2019}
}

@article{che2018grud,
  title={Recurrent Neural Networks for Multivariate Time Series with Missing Values},
  author={Che, Zhengping and Purushotham, Sanjay and Cho, Kyunghyun and Sontag, David and Liu, Yan},
  journal={Scientific Reports},
  volume={8},
  number={1},
  pages={6085},
  year={2018}
}

@inproceedings{lipton2016missing,
  title={Directly Modeling Missing Data in Sequences with {RNNs}: Improved Classification of Clinical Time Series},
  author={Lipton, Zachary C. and Kale, David C. and Wetzel, Randall},
  booktitle={Proceedings of the 1st Machine Learning for Healthcare Conference (MLHC)},
  volume={56},
  pages={253--270},
  year={2016}
}

@inproceedings{cao2025leopard,
  title={Making Serverless Pay-for-Use a Reality with {Leopard}},
  author={Cao, Tingjia and Arpaci-Dusseau, Andrea C. and Arpaci-Dusseau, Remzi H. and Caraza-Harter, Tyler},
  booktitle={22nd USENIX Symposium on Networked Systems Design and Implementation (NSDI)},
  pages={189--204},
  year={2025}
}

@inproceedings{sinha2025alap,
  title={{ALAP}: Intent-Based Serverless Computing via Delayed Decision-Making},
  author={Sinha, Prasoon and Kaffes, Kostis and Yadwadkar, Neeraja J.},
  booktitle={Proceedings of the ACM Symposium on Cloud Computing (SoCC)},
  pages={831--846},
  year={2025}
}

@inproceedings{fuerst2021faascache,
  title={{FaasCache}: Keeping Serverless Computing Alive with Greedy-Dual Caching},
  author={Fuerst, Alexander and Sharma, Prateek},
  booktitle={Proceedings of the 26th ACM International Conference on Architectural Support for Programming Languages and Operating Systems (ASPLOS)},
  pages={386--400},
  year={2021}
}

@inproceedings{delimitrou2014quasar,
  title={{Quasar}: Resource-Efficient and {QoS}-Aware Cluster Management},
  author={Delimitrou, Christina and Kozyrakis, Christos},
  booktitle={Proceedings of the 19th International Conference on Architectural Support for Programming Languages and Operating Systems (ASPLOS)},
  pages={127--144},
  year={2014}
}

@article{xiao2026arltangram,
  title={{ARL-Tangram}: Unleash the Resource Efficiency in Agentic Reinforcement Learning},
  author={Xiao, Bangjun and Zhao, Yihao and Deng, Xiangwei and Yu, Shihua and Xiang, Yuxing and Liu, Huaqiu and Wang, Qiying and Zhao, Liang and Zhang, Hailin and Liu, Xuanzhe and Jin, Xin and Luo, Fuli},
  journal={arXiv preprint arXiv:2603.13019},
  year={2026}
}

@article{li2025continuum,
  title={Continuum: Efficient and Robust Multi-Turn {LLM} Agent Scheduling with {KV} Cache Time-to-Live},
  author={Li, Hanchen and He, Runyuan and Mang, Qiuyang and Zhang, Qizheng and Mao, Huanzhi and Chen, Xiaokun and Zhou, Hangrui and Zhang, Huanchen and Cheung, Alvin and Gonzalez, Joseph and Stoica, Ion},
  journal={arXiv preprint arXiv:2511.02230},
  year={2025}
}

@article{wu2026crab,
  title={Crab: A Semantics-Aware Checkpoint/Restore Runtime for Agent Sandboxes},
  author={Wu, Tianyuan and Chang, Chaokun and Cao, Lunxi and Gao, Wei and Wang, Wei},
  journal={arXiv preprint arXiv:2604.28138},
  year={2026}
}

@inproceedings{rzadca2020autopilot,
  title={Autopilot: Workload Autoscaling at {Google}},
  author={Rzadca, Krzysztof and Findeisen, Pawel and Swiderski, Jacek and Zych, Przemyslaw and Broniek, Przemyslaw and Kusmierek, Jarek and Nowak, Pawel and Strack, Beata and Witusowski, Piotr and Hand, Steven and Wilkes, John},
  booktitle={Proceedings of the Fifteenth European Conference on Computer Systems (EuroSys)},
  pages={16:1--16:16},
  year={2020}
}

@inproceedings{cortez2017resourcecentral,
  title={{Resource Central}: Understanding and Predicting Workloads for Improved Resource Management in Large Cloud Platforms},
  author={Cortez, Eli and Bonde, Anand and Muzio, Alexandre and Russinovich, Mark and Fontoura, Marcus and Bianchini, Ricardo},
  booktitle={Proceedings of the 26th Symposium on Operating Systems Principles (SOSP)},
  pages={153--167},
  year={2017}
}

@inproceedings{verma2015borg,
  title={Large-Scale Cluster Management at {Google} with {Borg}},
  author={Verma, Abhishek and Pedrosa, Luis and Korupolu, Madhukar and Oppenheimer, David and Tune, Eric and Wilkes, John},
  booktitle={Proceedings of the Tenth European Conference on Computer Systems (EuroSys)},
  pages={1--17},
  year={2015}
}

@inproceedings{weiner2022tmo,
  title={{TMO}: Transparent Memory Offloading in Datacenters},
  author={Weiner, Johannes and Agarwal, Niket and Schatzberg, Dan and Yang, Leon and Wang, Hao and Sanouillet, Blaise and Sharma, Bikash and Heo, Tejun and Jain, Mayank and Tang, Chunqiang and Skarlatos, Dimitrios},
  booktitle={Proceedings of the 27th ACM International Conference on Architectural Support for Programming Languages and Operating Systems (ASPLOS)},
  pages={609--621},
  year={2022}
}

@inproceedings{shahrad2020serverless,
  title={Serverless in the Wild: Characterizing and Optimizing the Serverless Workload at a Large Cloud Provider},
  author={Shahrad, Mohammad and Fonseca, Rodrigo and Goiri, {\'I}{\~n}igo and Chaudhry, Gohar and Batum, Paul and Cooke, Jason and Laureano, Eduardo and Tresness, Colby and Russinovich, Mark and Bianchini, Ricardo},
  booktitle={USENIX Annual Technical Conference (ATC)},
  pages={205--218},
  year={2020}
}

@misc{linux_cgroupv2,
  title={Control Group v2},
  author={Heo, Tejun},
  howpublished={Linux Kernel Documentation},
  url={https://docs.kernel.org/admin-guide/cgroup-v2.html},
  note={Original document dated October 2015; consulted against Linux kernel 5.14 host and Linux 7.4.0 documentation snapshot (accessed Dec.\ 2026)},
  year={2015}
}

@misc{linux_proc,
  title={The \texttt{/proc} Filesystem},
  author={{Linux Kernel Documentation}},
  howpublished={Linux Kernel Documentation (Linux 7.4.0)},
  url={https://docs.kernel.org/filesystems/proc.html},
  note={Documents \texttt{smaps}, \texttt{smaps\_rollup}, and Proportional Set Size (PSS); accessed Dec.\ 2026},
  year={2026}
}
\bibliographystyle{icml2027}

\newpage
\appendix
\onecolumn
\setlength{\floatsep}{7pt plus 2pt minus 2pt}
\setlength{\textfloatsep}{9pt plus 2pt minus 2pt}
\setlength{\intextsep}{8pt plus 2pt minus 2pt}
\setcounter{topnumber}{4}
\setcounter{totalnumber}{4}
\renewcommand{\topfraction}{0.92}
\renewcommand{\bottomfraction}{0.0}
\renewcommand{\textfraction}{0.06}
\renewcommand{\floatpagefraction}{0.82}

\section{Layer 1 Details: Causal Memory Risk Model}
\label{app:l1}

\subsection{Multimodal Feature Construction and \texorpdfstring{$L_{\mathrm{txt}} = 1792$}{L\_txt = 1792} Token Budget}
\label{app:input_features}
\label{app:token_budget}

At the command-ready point $t_{\mathrm{cmd}}$ (immediately after the LLM finishes emitting
a command and strictly before the tool process forks), Layer~1 constructs all features
under two strict causal rules: (1)~every numeric \texttt{procfs} scan $j$ must satisfy
$t_{\mathrm{avail}, j} < t_{\mathrm{cmd}}$, and (2)~all numeric workspace measurements,
session tool statistics, and script snippets come solely from completed calls with
$t_{\mathrm{rpc,end}} < t_{\mathrm{cmd}}$.

\textbf{Numeric Prefix Construction ($130$ Tokens).}
For each $D$-dimensional numerical feature group
$\mathbf{u}\in(\mathbb{R}\cup\{\mathrm{NaN}\})^D$,
\texttt{MissingEmbedding} constructs a binary validity mask
$\mathbf{m}\in\{0,1\}^D$, where $m_d=1$ indicates an observed
value and $m_d=0$ indicates a missing value.
Each missing entry is replaced with a learnable parameter
$\theta_{\mathrm{miss},d}$ initialized to $0.02$:
\begin{equation}
  \tilde{u}_d =
  \begin{cases}
    u_d, & m_d=1,\\
    \theta_{\mathrm{miss},d}, & m_d=0.
  \end{cases}
  \label{eq:missing_value}
\end{equation}
Following missingness-aware sequence
modeling~\cite{lipton2016missing,che2018grud}, we concatenate
the resulting feature vector $\tilde{\mathbf{u}}$ with its
validity mask $\mathbf{m}$ to explicitly distinguish missing
observations from measured zeros.
A two-layer MLP with GELU activation projects the concatenated
vector into the backbone's embedding space:
\begin{equation}
  \mathbf{e}_{\mathrm{num}}(\mathbf{u})
  = W_2\,\mathrm{GELU}\bigl(
  W_1[\tilde{\mathbf{u}};\mathbf{m}]+\mathbf{b}_1
  \bigr)+\mathbf{b}_2,
  \label{eq:missing_embed}
\end{equation}
where $W_1\in\mathbb{R}^{d_p\times 2D}$ and
$W_2\in\mathbb{R}^{d_h\times d_p}$ are learnable weight matrices
with corresponding biases $\mathbf{b}_1$ and $\mathbf{b}_2$.
We set the MLP hidden dimension to $d_p=256$ and the backbone
embedding dimension to $d_h=1024$.
Three independent \texttt{MissingEmbedding} modules jointly
account for $807{,}201$ parameters ($0.134\%$ of the full model)
and encode the following three numerical feature groups:
\begin{enumerate}
  \item Historical Execution-Process PSS sequence ($T_{\mathrm{seq}} = 128$,
    $D_{\mathrm{seq}} = 4 \to 128$ tokens): the latest $128$ causal scans satisfying
    $t_{\mathrm{avail}, j} < t_{\mathrm{cmd}}$. When fewer than $128$ scans exist, leading
    empty slots remain $\mathrm{NaN}$ (never zero-filled) and are skipped by setting
    \texttt{attention\_mask} to \texttt{False}. Each step carries four values: (i)~log-scaled
    PSS $\ln(1 + x_j / S_{\mathrm{pss}})$, where $S_{\mathrm{pss}} = 555.38\,\mathrm{MiB}$
    is the training-set $90$th percentile of positive PSS; (ii)~relative time offset
    $(t_{\mathrm{samp}, j} - t_{\mathrm{cmd}}) / 30\,\mathrm{s}$; (iii)~inter-sample gap
    $\Delta t_{\mathrm{gap}, j} / 2\,\mathrm{s}$; and (iv)~kernel scan latency
    $(t_{\mathrm{avail}, j} - t_{\mathrm{samp}, j}) / 2\,\mathrm{s}$.
  \item Extended PSS and session tool memory summary ($D_{\mathrm{sum}} = 13 \to 1$ token):
    $7$ recent PSS window statistics (latest, mean, standard deviation, maximum, ramp
    slope, and quantiles) plus $6$ causal session memory features—session maximum completed
    tool PSS $\ln(1 + M_{\mathrm{sess\_max}})$, same-command-family maximum PSS
    $\ln(1 + M_{\mathrm{fam\_max}})$, maximum prior tool duration
    $\ln(1 + D_{\mathrm{max\_tool}})$, completed tool count $\ln(1 + C_{\mathrm{done}})$,
    fraction of prior tools with non-zero PSS $r_{\mathrm{pos}}$, and active resident PSS at
    $t_{\mathrm{cmd}}$, $\ln(1 + x_{\mathrm{act}})$. All continuous statistics use robust
    normalization from training-set median and $\mathrm{P90} - \mathrm{P10}$ span only.
  \item Extended runtime and workspace file-size summary ($D_{\mathrm{rt}} = 16 \to 1$
    token): $10$ process-tree and runtime indicators, $4$ log-scaled workspace directory
    sizes (\texttt{build\_artifact}, \texttt{source\_config}, \texttt{other},
    \texttt{git\_metadata}), the largest known input file referenced by the current command
    $\ln(1 + F_{\mathrm{ref\_mib}})$, and a binary flag $I_{\mathrm{script}} \in \{0, 1\}$
    marking whether the invoked script was previously viewed or created in the session.
\end{enumerate}

\textbf{Selecting Agent Context.}
The pending command alone may reveal little about input size or the
operations performed by a referenced script. Layer~1 therefore uses
file references in the command to search earlier outputs and script
records in reverse chronological order. A separate session summary
combines recent calls with those that reached the highest PSS, so
that a long sequence of lightweight calls does not displace evidence
of earlier bursts. As shown in \cref{tab:prompt_budget}, Layer~1
selects the content of each section before applying token limits.

\begin{table*}[!t]
  \caption{Selection rules and token budgets for the six prompt
    sections. The command budget includes all section headers
    and the final prompt line.}
  \label{tab:prompt_budget}
  \vskip 0.05in
  \centering
  \small
  \setlength{\tabcolsep}{4pt}
  \renewcommand{\arraystretch}{1.12}
  \begin{tabularx}{\linewidth}{@{}
    >{\raggedright\arraybackslash}p{0.235\linewidth}
    c >{\raggedright\arraybackslash}X@{}}
    \toprule
    Section & Tokens & Selection rule \\
    \midrule
    \texttt{TASK} & $128$ &
    Use the original task description supplied by the user. \\
    \addlinespace
    \texttt{SESSION TOOL MEMORY} & $288$ &
    Start with a one-line session summary. Among completed calls
    with peak PSS of at least $16\,\mathrm{MiB}$, select the two
    with the highest peaks. Merge them with the five most recent
    completed calls and remove duplicates. For each retained call,
    report its duration and peak PSS alongside the command, with
    whitespace collapsed and the command limited to $96$ characters. \\
    \addlinespace
    \texttt{FILESYSTEM \& DATA SCALE} & $224$ &
    Report aggregate sizes for the four directory groups and
    identify active non-daemon child processes. Extract data
    filenames from the command using regular expressions. Keep up to eight
    lines of prior output that mention these names or report file
    sizes or data dimensions. Limit each line to $130$ characters
    and record the largest known size among the referenced files. \\
    \addlinespace
    \texttt{SCRIPT \& COMPLEXITY GROUNDING} & $384$ &
    Identify the command family and keywords associated with
    memory-intensive operations. For up to three referenced source
    files or Makefiles, retrieve code previously viewed or written
    by the agent. Select lines beginning with \texttt{import},
    \texttt{from}, or \texttt{\#include}, as well as lines matching
    a list of over $50$ keywords. Keep at most ten lines
    per file and $140$ characters per line. \\
    \addlinespace
    \texttt{RECENT TOOL OUTPUTS} & $256$ &
    Use the outputs of the two most recent completed calls.
    For each output longer than $700$ characters, retain the first
    and last $350$ characters separated by an ellipsis. \\
    \addlinespace
    \texttt{CURRENT SHELL COMMAND} & $\geq 512$ &
    Include the pending command with its working directory,
    command category, and timeout. \\
    \bottomrule
  \end{tabularx}
\end{table*}

\textbf{Token Allocation and Truncation.}
Layer~1 allocates $L_{\mathrm{txt}}=1{,}792$ tokens to the text prompt.
The first five sections collectively occupy at most $1{,}280$
tokens, reserving the remaining $512$ tokens for the pending command. 
Any unused quota from the preceding sections
is reassigned to the command section, allowing longer commands to
retain more information.

Let $h$ denote the number of tokens used by all section headers and
the final prompt line \texttt{\textbackslash nPREDICT RISK TIERS:}.
For each of the first five sections, let $\ell_s$ denote its length
after content selection and $q_s$ its quota in \cref{tab:prompt_budget}.
After accounting for formatting, the token budget available for the
command and its execution metadata is
\begin{equation}
  q_{\mathrm{cmd}}
  = L_{\mathrm{txt}}-h-\sum_{s=1}^{5}\min(\ell_s,q_s)
  = 512-h+\sum_{s=1}^{5}\max(0,q_s-\ell_s).
  \label{eq:l1_command_budget}
\end{equation}

To preserve information at both ends of an overlong section,
Layer~1 truncates its middle. Given a quota of $q$ tokens, it reserves
five tokens for the marker
\texttt{\textbackslash n[TRUNCATED]\textbackslash n}.
It retains the first $\lceil(q-5)/2\rceil$ tokens and the last
$\lfloor(q-5)/2\rfloor$ tokens, placing the marker between them.
This rule also applies to the command section when its contents
exceed $q_{\mathrm{cmd}}$.

The frozen Qwen3-0.6B embedding layer encodes the assembled prompt.
With the $130$ numerical prefix tokens, the input length is at most
$1{,}922$ tokens. For the $15{,}490$ Qwen3-30B windows, the median
text length ranges from $895$ to $902$ tokens across splits.
The selected text fits without token-level truncation in $94.3\%$
of training windows and $95.2\%$ of windows in each of the validation
and test splits. Coverage ranges from $97.1\%$ to $98.2\%$ across
the DeepSeek-V4.1-flash splits.

\subsection{Backbone LoRA Adaptation and Training Details}
\label{app:lora}

Layer~1 uses the full $28$-layer \texttt{Qwen/Qwen3-0.6B} backbone ($d_h = 1024$) with the
final RMSNorm retained and the autoregressive language-modeling head (\texttt{lm\_head})
removed, avoiding any layer-truncation hyperparameter. The input token embedding table is
kept frozen (\texttt{embedding\_trainable = False}) so fine-tuning on tool traces does not
distort pretrained command and code representations. Low-Rank Adaptation
(LoRA)~\cite{hu2022lora} is injected across all $28$ Transformer layers into every
self-attention projection (\texttt{q\_proj}, \texttt{k\_proj}, \texttt{v\_proj},
\texttt{o\_proj}) and feed-forward gated MLP projection (\texttt{gate\_proj},
\texttt{up\_proj}, \texttt{down\_proj}) with rank $r = 8$, scaling factor
$\alpha_{\mathrm{lora}} = 16$, and dropout $p_{\mathrm{lora}} = 0.05$.

Out of $601{,}909{,}543$ total parameters ($\approx 0.60\mathrm{B}$), only $5{,}859{,}623$
parameters ($0.973\%$) are trainable: $5{,}046{,}272$ ($0.838\%$) in the $28$-layer LoRA
adapters, $807{,}201$ ($0.134\%$) in the three \texttt{MissingEmbedding} prefix modules,
and $6{,}150$ ($0.001\%$) in the single linear monotone hazard head
(\texttt{Linear(1024, 6)}). Models are trained end-to-end with \texttt{AdamW}~\cite{loshchilov2019adamw} (initial
learning rate $2 \times 10^{-4}$, weight decay $0.01$, $5\%$ linear warmup followed by
linear decay, global gradient $L_2$ norm clipping at $1.0$, and \texttt{bfloat16} mixed
precision) using micro-batch size $8$ with $4$ accumulation steps (effective batch size
$32$) for up to $5$ epochs, with early stopping (\texttt{patience = 2}) selected strictly
on the validation ordinal survival loss $\mathcal{L}_{\mathrm{ord}}^{\mathrm{val}}$. 
For the controlled
\texttt{0.6B w/o LoRA} ablation in \cref{fig:pred_bar}, all $28$ Transformer layers and
token embeddings remain completely frozen ($0$ LoRA parameters), leaving only the
$813{,}351$ parameters of \texttt{MissingEmbedding} and the linear head trainable under
identical inputs, loss, optimizer, and random seed ($42$).

\subsection{Training-Set Memory Risk Tier Selection}
\label{app:l1_tiers}

Based solely on the empirical distribution of peak Execution-Process
PSS across training-set tool calls, as shown in
\cref{tab:train_tiers}, we select the ordered thresholds
$\boldsymbol{\tau}=(0,16,48,80,128,256)\,\mathrm{MiB}$ to distinguish
different levels of memory demand while keeping typical Python
startup peaks within a single interval.

\begin{table}[!t]
  \caption{Empirical peak PSS distribution across all training calls from Qwen3-30B.}
  \label{tab:train_tiers}
  \vskip 0.05in
  \centering
  \small
  \resizebox{\textwidth}{!}{%
  \begin{tabular}{@{}lccl@{}}
    \toprule
    Peak PSS Interval & Train Calls (Share) & Median PSS & Typical Workload Behavior \\
    \midrule
    $0\,\mathrm{MiB}$ & $5{,}759$ ($51.92\%$) & $0.00\,\mathrm{MiB}$ & Idle / built-in shell commands (\texttt{pwd}, \texttt{echo}) \\
    $(0, 16)\,\mathrm{MiB}$ & $729$ ($6.57\%$) & $4.95\,\mathrm{MiB}$ & Lightweight native utilities (\texttt{ls}, \texttt{grep}, \texttt{cat}, \texttt{git status}) \\
    $[16, 48)\,\mathrm{MiB}$ & $1{,}367$ ($12.32\%$) & $31.85\,\mathrm{MiB}$ & Minimal \texttt{python3} scripts and small shell pipelines \\
    $[48, 80)\,\mathrm{MiB}$ & $2{,}898$ ($26.12\%$) & $64.94\,\mathrm{MiB}$ & Standard Python runtime + library imports (no large data) \\
    $[80, 128)\,\mathrm{MiB}$ & $140$ ($1.26\%$) & $95.88\,\mathrm{MiB}$ & Moderate \texttt{pytest} runs, table reads, small builds \\
    $[128, 256)\,\mathrm{MiB}$ & $40$ ($0.36\%$) & $162.55\,\mathrm{MiB}$ & Large test suites, scientific computing, multi-file builds \\
    $\ge 256\,\mathrm{MiB}$ & $160$ ($1.44\%$) & $727.67\,\mathrm{MiB}$ & Extreme surges (\texttt{openpyxl}/\texttt{pandas}, \texttt{gcc -j}, \texttt{stan}, \texttt{qemu}) \\
    \bottomrule
  \end{tabular}}
\end{table}

\subsection{Memory Reservation Estimation Details}
\label{app:calib}
\label{app:l1_calib}

Layer~1 converts the six monotone exceedance probabilities
$\mathbf{P} = (P_0, \dots, P_5)$ over $\boldsymbol{\tau} = (0, 16, 48, 80, 128, 256)\,\mathrm{MiB}$
into the single initial memory reservation $R_i$ passed to Layer~2 in two steps:
\begin{enumerate}
  \item \textbf{Zero-Activity Screening:} Because $51.92\%$ of training calls incur zero
    measurable Execution-Process PSS ($Y_i = 0$), applying a continuous expectation
    directly would assign non-zero reservations to trivial built-in commands. We calibrate
    a single activity cutoff $\theta_0 = 0.73$ strictly using the training set; whenever
    $P_0 < \theta_0$, Layer~1 sets $R_i = 0\,\mathrm{MiB}$ so idle commands bypass
    reservation accounting immediately.
  \item \textbf{Conditional Piecewise Survival Integral:} For calls with $P_0 \ge \theta_0$,
    conditioning on positive memory usage yields conditional survival rates
    $P_m / P_0 \in [0, 1]$ for $m \in \{0, \dots, 5\}$ (with $P_0 / P_0 = 1$). Closing the
    top interval at $\tau_M = 450\,\mathrm{MiB}$ gives interval widths
    $\Delta\tau_m = \tau_{m+1} - \tau_m = (16, 32, 32, 48, 128, 194)\,\mathrm{MiB}$.
    Integrating the conditional survival function via \cref{eq:expected_load} produces
    $R_i = \sum_{m=0}^{5} (P_m / P_0)\,\Delta\tau_m \in [16, 450]\,\mathrm{MiB}$,
    which increases smoothly with tail burst risk and serves directly as the initial
    reservation for Layer~2 and Layer~3.
\end{enumerate}

Although the highest bin ($\ge 256\,\mathrm{MiB}$) has a heavy-tailed empirical median of
$727.67\,\mathrm{MiB}$ (\cref{tab:train_tiers}), we deliberately cap the final interval at
$\tau_M = 450\,\mathrm{MiB}$ as a bounded initial soft reservation rather than an unbiased
tail-mean estimate. Because calls above $256\,\mathrm{MiB}$ account for only $1.44\%$ of
training calls, setting a much larger $\tau_M$ would amplify small upper-tier probability
errors into excessive reservations for ordinary commands and unnecessarily restrict
concurrency. Instead, $R_i$ only needs to separate heavy bursts from routine calls for
initial staggering in Layer~2, while any tool whose actual footprint exceeds
$450\,\mathrm{MiB}$ during execution has its active reservation $\hat{M}_i(t)$ raised
dynamically from live \texttt{procfs} readings by Layer~3 (L3-2,
Appendix~\ref{app:l3_details}).

\section{Layer 2 and Layer 3 Implementation Details}
\label{app:method}
\label{app:hyperparams}

\subsection{System Constants and Hyperparameters}
\label{app:constants}

\cref{tab:hyperparams} summarizes the configuration constants across Layers~1--3 used in
our experiments.

\begin{table}[!t]
  \caption{Configuration constants across the three \sys{} layers.}
  \label{tab:hyperparams}
  \vskip 0.05in
  \centering
  \resizebox{\textwidth}{!}{%
  \begin{tabular}{@{}lll@{}}
    \toprule
    Layer & Parameter / Mechanism & Value / Specification \\
    \midrule
    \multirow{4}{*}{Layer 1 (Risk Model)} & Numeric prefix (\texttt{MissingEmbedding}) & $128$-step PSS sequence + $13$-D summary + $16$-D runtime/FS $\to$ $130$ prefix tokens ($0.81\mathrm{M}$ params, $0.134\%$) \\
     & Text prompt budget $L_{\mathrm{txt}}$ & $1{,}792$ tokens (sufficient to cover $94.3\%$--$98.2\%$ of
input windows without truncation) \\
     & Ordered thresholds $\boldsymbol{\tau}$ & $(0, 16, 48, 80, 128, 256)\,\mathrm{MiB}$ ($M=6$; final interval upper bound $\tau_M = 450\,\mathrm{MiB}$) \\
     & Zero-activity gate $\theta_0$ & $0.73$ (calls with $P_0 < \theta_0$ receive $R_i = 0\,\mathrm{MiB}$; otherwise $R_i$ via \cref{eq:expected_load}) \\
    \midrule
    \multirow{5}{*}{Layer 2 (Scheduler)} & Control interval $\Delta t_{\mathrm{ctrl}}$ & $0.25\,\mathrm{s}$ (shared with asynchronous Layer~3 \texttt{procfs} polling) \\
     & Selective Tool Suspension & $x_{\mathrm{ret},i}(t) \le \min(24\,\mathrm{MiB}, 0.5\,\hat{M}_i(t))$ and suspension savings $\Delta_i(t) \ge 8\,\mathrm{MiB}$ \\
     & Per-agent wait cap $T_{\mathrm{hold}}^{(i)}$ & $50\,\mathrm{s}$ (Qwen3-30B) / $95\,\mathrm{s}$ (DeepSeek-V4.1-flash) \\
     & Peak-aware admission & Evaluate $\mathcal{W}$ in ascending $\hat{M}_i(t)$; admit $i$ into $\mathcal{F}$ when $B(t) + \Delta_i(t) \le C_{\mathrm{cap}}$ \\
     & Bypass \& Progress Guarantee & Time-sensitive tools enter $\mathcal{R}$ directly. If $\mathcal{R}=\mathcal{F}=\varnothing$ and $\mathcal{W}\neq\varnothing$, admit $\arg\min_{i\in\mathcal{W}}\Delta_i(t)$ \\
    \midrule
    \multirow{4}{*}{Layer 3 (Refinement)} & L3-1: Rapid Growth Adjustment & Early ramp ($\Delta\tau_i \le 1.5\,\mathrm{s}$, $x_{\mathrm{ret},i}(t) \le 24\,\mathrm{MiB}$, $v'_i \ge 32\,\mathrm{MiB/s}$) under contention $\to \hat{M}_i(t) \leftarrow \max(\hat{M}_i(t),\, x_{\mathrm{ret},i}(t) + 1.75\,v'_i)$ \\
     & L3-2: Peak Exceedance Lift & Active non-drained usage ($x_{\mathrm{ret},i}(t) > 0.20\,v_{\max,i}(t)$) with $v_{\max,i}(t) > \hat{M}_i(t)$ $\to$ keep running, $\hat{M}_i(t) \leftarrow \max(\hat{M}_i(t),\, 1.30\,v_{\max,i}(t))$ \\                          
    & L3-3: Post-Burst Release & $\Delta\tau_i \ge 1.5\,\mathrm{s}$, peak reached ($v_{\max,i}(t) \ge R_i$), drained ($x_{\mathrm{ret},i}(t) \le 0.20\,v_{\max,i}(t)$) $\to$ track $\hat{M}_i(t) \leftarrow x_{\mathrm{ret},i}(t)$ (L3-2 suppressed while           
    drained) \\
     & L3-4: Active Reservation Hold & Running tool not yet meeting Post-Burst Release $\to$ maintain active $\hat{M}_i(t)$ until burst drains or tool exits \\
    \bottomrule
  \end{tabular}}
\end{table}

\subsection{Layer 2 Peak-Aware Adaptive Scheduling Details}
\label{app:l2_details}

\textbf{Peak-Aware Admission, Tie-Breaking, and Progress Guarantee.}
Unlike workload-level QoS reservation systems that allocate fixed container resources across
tasks~\cite{delimitrou2014quasar}, Layer~2 dynamically accounts for both active burst
reservations and resident keep-alive memory held by paused containers~\cite{fuerst2021faascache}.
Using \cref{eq:baseline_memory}, Layer~2 computes the baseline aggregate reservation
$B(t) = \sum_{l \in \mathcal{R}} \hat{M}_l(t) + \sum_{k \in \mathcal{W}} x_{\mathrm{ret},k}(t)$
and scans candidates $i \in \mathcal{W}$ in ascending order of $\hat{M}_i(t)$ (breaking
ties by smaller incremental demand $\Delta_i(t)$ and lower agent index). Each candidate
satisfying $B(t) + \Delta_i(t) \le C_{\mathrm{cap}}$ is added to $\mathcal{F}$ and
increments $B(t)$ by $\Delta_i(t)$. Whenever both $\mathcal{R}$ and
$\mathcal{F}$ are empty while $\mathcal{W}$ is nonempty, the Progress Guarantee
admits $i^\star = \arg\min_{i \in \mathcal{W}} \Delta_i(t)$ so the host never stalls.
All agents in $\mathcal{W} \setminus \mathcal{F}$ remain suspended until the next
$0.25\,\mathrm{s}$ scheduling step.

\textbf{Per-Agent Waiting Time Limit.}
To bound scheduling delays, Layer~2 limits the cumulative suspension
time of each agent to $T_{\mathrm{hold}}^{(i)}=50\,\mathrm{s}$ on Qwen3-30B
and $95\,\mathrm{s}$ on DeepSeek-V4.1-flash over its entire execution.

\subsection{Layer 3 Runtime Memory Reservation Refinement Rules}
\label{app:l3_details}

At each $0.25\,\mathrm{s}$ control tick $t$, Layer~3 inspects completed causal
\texttt{procfs} scans ($t_{\mathrm{avail}} < t$) for each active tool call $i$, tracking
its elapsed active execution time $\Delta\tau_i$ (excluding suspended intervals), current
retained PSS $x_{\mathrm{ret},i}(t)$, running peak $v_{\max,i}(t)$, and recent memory
growth rate $v'_i$ between consecutive scans. Layer~3 updates the active reservation
$\hat{M}_i(t)$ through two complementary pairs of rules (all constants are listed in
\cref{tab:hyperparams}):

\textbf{Adaptive Reservation Adjustment.}
\begin{enumerate}
  \item \textbf{L3-1: Rapid Growth Adjustment.} During early execution
    ($\Delta\tau_i \le 1.5\,\mathrm{s}$), if an initially lightweight call still within
    the low-memory safety gate ($x_{\mathrm{ret},i}(t) \le 24\,\mathrm{MiB}$) exhibits
    rapid memory growth ($v'_i \ge 32\,\mathrm{MiB/s}$) under host contention, Layer~3
    applies a short-horizon linear projection,
    $\hat{M}_i(t) \leftarrow \max\bigl(\hat{M}_i(t),\, x_{\mathrm{ret},i}(t) + 1.75\, v'_i\bigr)$,
    enabling Layer~2 to suspend the call before substantial allocation occurs.
  \item \textbf{L3-2: Peak Exceedance Lift.}
During a memory-intensive phase, the observed peak
$v_{\max,i}(t)$ may exceed the current reservation $\hat{M}_i(t)$.
If the burst remains active, as indicated by
$x_{\mathrm{ret},i}(t)>0.20\,v_{\max,i}(t)$, Layer~3 raises
the reservation to $\hat{M}_i(t)\leftarrow1.30\,v_{\max,i}(t)$
whenever such an exceedance occurs.
This adjustment restricts subsequent admissions in Layer~2
while allowing the running tool to proceed without retaining
substantial memory through suspension.
\end{enumerate}

\textbf{Dynamic Reservation Duration.}
\begin{enumerate}
  \setcounter{enumi}{2}
  \item \textbf{L3-3: Post-Burst Release.}
A tool may continue executing after its memory-intensive phase
ends. Once the active execution time reaches
$\Delta\tau_i\geq1.5\,\mathrm{s}$ and the observed peak satisfies
$v_{\max,i}(t)\geq R_i$, Layer~3 considers the burst to have
subsided when $x_{\mathrm{ret},i}(t)\leq0.20\,v_{\max,i}(t)$.
While this condition holds, Layer~3 sets
$\hat{M}_i(t)\leftarrow x_{\mathrm{ret},i}(t)$ at each control
step, releasing excess capacity before the tool completes.
  \item \textbf{L3-4: Active Reservation Hold.} While a running tool has neither
    satisfied Post-Burst Release nor terminated, Layer~3 maintains its active reservation
    $\hat{M}_i(t)$ across ticks (raising it if L3-2 triggers). This protects slow-starting
    builds and multi-stage computations from premature reservation expiration while
    avoiding unnecessary holds once bursts drain.
\end{enumerate}

\section{Extended Experimental Results for Qwen3-30B and DeepSeek-V4.1-flash}
\label{app:results}

This appendix presents extended experimental results across both agent backbones,
organized by evaluation topic with Qwen3-30B reported first followed by
DeepSeek-V4.1-flash in each subsection.

\subsection{Dataset Construction, Group-Disjoint Splitting, and Trace Replay}
\label{app:dataset_split}

\textbf{Trace Collection and Filtering.}
Each benchmark task executes inside an isolated container environment built on
OpenSandbox~\cite{opensandbox2025}—analogous to lightweight microVM isolation in
serverless clouds~\cite{agache2020firecracker}—and driven by continuous-batching LLM
serving~\cite{yu2022orca,kwon2023vllm} running either Qwen3-30B or DeepSeek-V4.1-flash.
A host-side profiler polls Linux \texttt{/proc/<pid>/smaps\_rollup} asynchronously
(target interval $0.1\mathrm{s}$), recording per-process PSS, scan start and
completion timestamps ($t_{\mathrm{samp}}$ and $t_{\mathrm{avail}}$), issued shell
commands, and workspace file-size snapshots at task start, tool boundaries, and periodic
checkpoints. Missing or invalid scans are preserved as explicit $\mathrm{NaN}$ values
rather than imputed with zero. 

\textbf{Trace Splitting Protocol.}
For each backbone, we partition the $1{,}000$ execution traces into
training, validation, and test sets containing $700$, $150$, and
$150$ traces, respectively, using a fixed random seed of $42$.
We then construct tool-call windows independently within each split,
yielding $11{,}093/2{,}028/2{,}369$ windows for Qwen3-30B and
$8{,}804/1{,}829/1{,}033$ for DeepSeek-V4.1-flash in training,
validation, and test order.

\textbf{Event-Driven Trace Replay.}
We replay the same traces and arrival schedules for all schedulers.
These traces are collected independently of those used to train
and evaluate Layer~1. During a suspension of $d$ seconds, the
simulator holds the agent's Execution-Process PSS at its value
when suspension begins and delays all subsequent tool events and
memory scans for that agent by $d$ seconds. Since each recorded
PSS trace is piecewise constant, evaluating aggregate PSS at every
change point yields the exact peak of the replayed traces.

For each run, we verify that the training and test sets share no
tasks and that the predictor and its calibration parameters remain
fixed. Replay preserves missing observations and exposes a measurement
to causal schedulers only if its scan completed before the decision
time $t$. Only the 10s Oracle can access future PSS measurements
within its $10\,\mathrm{s}$ lookahead window.

\subsection{History Baseline and Peak Memory Prediction}
\label{app:history_baseline}
\label{app:offline}

\textbf{History Baseline.}
Inspired by the use of historical resource measurements in
Autopilot~\cite{rzadca2020autopilot} and Kubernetes Vertical Pod
Autoscaling, \texttt{History} estimates the peak memory demand of
the pending call from past observations in the same session.
It takes the maximum of the observed PSS values after applying
exponential decay to reduce the influence of older bursts.

Let $t_i$ denote the command-ready time of call $i$ in session $r$.
The history $\mathcal{H}_r(t_i)$ contains each valid PSS measurement
$p_j$ and its sampling time $s_j$ if the scan completed before $t_i$.
For a nonempty history and half-life $\tau$, the predicted peak is
\begin{equation}
  \hat{H}_i(t_i;\tau)
  = \max_{(s_j,p_j)\in\mathcal{H}_r(t_i)}
    p_j\,2^{-(t_i-s_j)/\tau}.
  \label{eq:history_baseline}
\end{equation}
If no valid measurements are available, \texttt{History} uses
$58.1\,\mathrm{MiB}$, the median nonzero peak in the training set.
Among the half-lives $\{15,30,60,120,300\}\,\mathrm{s}$,
$\tau=30\,\mathrm{s}$ yields the lowest validation mean absolute
error (MAE) of $22.57\,\mathrm{MiB}$. We use this half-life for testing.

\textbf{Effect of LoRA on Qwen3-30B Traces.}
As shown in \cref{tab:offline_tiers}(a), adapting the Layer~1
backbone with LoRA improves recall and reduces the false-positive
rate at every memory threshold. The largest recall gain occurs at
$128\,\mathrm{MiB}$, where recall rises from $76.19\%$ to $90.48\%$
while the false-positive rate falls from $4.39\%$ to $3.45\%$.

\textbf{Peak Memory Prediction on DeepSeek-V4.1-flash Traces.}
As shown in \cref{tab:offline_tiers}(b), \sys{} achieves higher
accuracy and lower false-positive rates than ToolSched's raw
declarations across all six thresholds. Its recall is lower at
the three lowest thresholds but higher at $80\,\mathrm{MiB}$
and above. At $256\,\mathrm{MiB}$, \sys{} identifies $95.24\%$ of
calls reaching the threshold, compared with $33.33\%$ for ToolSched.

\begin{figure}[!t]
  \centering
  \includegraphics[width=0.98\textwidth]{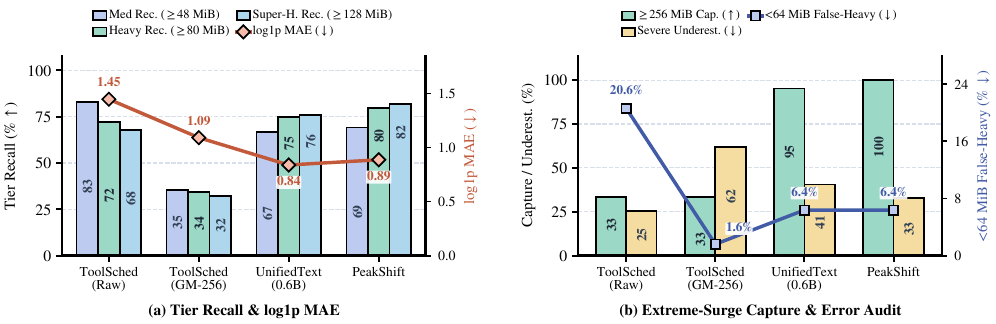}
  \caption{%
    Peak memory prediction on $1{,}033$ held-out DeepSeek-V4.1-flash
    windows. Panel~(a) reports recall (Rec.) and MAE on the
    $\log(1+x)$ scale, as in \cref{fig:pred_bar}.
    Panel~(b) measures how often calls peaking at or above
    $256\,\mathrm{MiB}$ are predicted to reach $128\,\mathrm{MiB}$.
    It also reports severe underestimation for peaks of at least
    $80\,\mathrm{MiB}$ (prediction below half the observed peak)
    and the false alarm rate for peaks below $64\,\mathrm{MiB}$.
  }
  \label{fig:app_dpsk_pred}
\end{figure}

\Cref{fig:app_dpsk_pred} further shows that ToolSched's calibration
using a sliding geometric mean over $256$ calls reduces recall at
$80\,\mathrm{MiB}$ from $72.15\%$ to $34.18\%$. Frequent low-memory
calls can reduce the scaling factor applied to subsequent
declarations, causing ToolSched to underestimate large bursts.
Replacing \texttt{MissingEmbedding} with \texttt{UnifiedText} also
reduces recall at all three upper thresholds.

\begin{table}[!t]
  \caption{%
    Peak memory prediction on held-out tool calls. Acc., Rec., and FPR
    denote accuracy, recall, and false-positive rate, respectively.
    Calls satisfying the peak PSS condition in each row are positive.
    Bold values indicate the better result for each metric.
    All \sys{} predictions satisfy the monotonicity constraint.
  }
  \label{tab:offline_tiers}
  \vskip 0.05in
  \centering
  \setlength{\tabcolsep}{3pt}
  \resizebox{\textwidth}{!}{%
  \begin{tabular}{@{}lcccccc@{\hspace{1.5em}}lcccccc@{}}
    \toprule
    \multicolumn{7}{c}{\textbf{(a) Qwen3-30B}}
    & \multicolumn{7}{c}{\textbf{(b) DeepSeek-V4.1-flash}} \\
    \cmidrule(r){1-7}\cmidrule(l){8-14}
    & \multicolumn{3}{c}{\texttt{0.6B w/o LoRA}}
    & \multicolumn{3}{c}{\sys{}}
    &
    & \multicolumn{3}{c}{\texttt{ToolSched (Raw)}}
    & \multicolumn{3}{c}{\sys{}} \\
    \cmidrule(lr){2-4}\cmidrule(lr){5-7}
    \cmidrule(lr){9-11}\cmidrule(lr){12-14}
    Peak PSS & Acc. & Rec. & FPR & Acc. & Rec. & FPR
    & Peak PSS & Acc. & Rec. & FPR & Acc. & Rec. & FPR \\
    \cmidrule(r){1-7}\cmidrule(l){8-14}
    $>0\,\mathrm{MiB}$
    & $84.63\%$ & $77.15\%$ & $9.79\%$
    & $\mathbf{86.91\%}$ & $\mathbf{82.00\%}$ & $\mathbf{9.43\%}$
    & $>0\,\mathrm{MiB}$
    & $74.35\%$ & $\mathbf{100.00\%}$ & $100.00\%$
    & $\mathbf{83.64\%}$ & $80.21\%$ & $\mathbf{6.42\%}$ \\
    $\ge 16\,\mathrm{MiB}$
    & $86.96\%$ & $85.45\%$ & $12.20\%$
    & $\mathbf{89.91\%}$ & $\mathbf{92.14\%}$ & $\mathbf{11.34\%}$
    & $\ge 16\,\mathrm{MiB}$
    & $69.99\%$ & $\mathbf{94.79\%}$ & $76.18\%$
    & $\mathbf{86.74\%}$ & $86.90\%$ & $\mathbf{13.57\%}$ \\
    $\ge 48\,\mathrm{MiB}$
    & $81.72\%$ & $91.51\%$ & $21.43\%$
    & $\mathbf{85.35\%}$ & $\mathbf{94.63\%}$ & $\mathbf{17.63\%}$
    & $\ge 48\,\mathrm{MiB}$
    & $60.21\%$ & $\mathbf{83.08\%}$ & $45.31\%$
    & $\mathbf{87.71\%}$ & $69.15\%$ & $\mathbf{7.81\%}$ \\
    $\ge 80\,\mathrm{MiB}$
    & $94.47\%$ & $83.72\%$ & $5.33\%$
    & $\mathbf{95.31\%}$ & $\mathbf{93.02\%}$ & $\mathbf{4.64\%}$
    & $\ge 80\,\mathrm{MiB}$
    & $75.61\%$ & $72.15\%$ & $24.11\%$
    & $\mathbf{92.06\%}$ & $\mathbf{79.75\%}$ & $\mathbf{6.92\%}$ \\
    $\ge 128\,\mathrm{MiB}$
    & $95.44\%$ & $76.19\%$ & $4.39\%$
    & $\mathbf{96.50\%}$ & $\mathbf{90.48\%}$ & $\mathbf{3.45\%}$
    & $\ge 128\,\mathrm{MiB}$
    & $83.06\%$ & $68.00\%$ & $16.17\%$
    & $\mathbf{90.61\%}$ & $\mathbf{82.00\%}$ & $\mathbf{8.95\%}$ \\
    $\ge 256\,\mathrm{MiB}$
    & $96.41\%$ & $75.00\%$ & $3.52\%$
    & $\mathbf{97.34\%}$ & $\mathbf{87.50\%}$ & $\mathbf{2.63\%}$
    & $\ge 256\,\mathrm{MiB}$
    & $92.84\%$ & $33.33\%$ & $5.93\%$
    & $\mathbf{95.35\%}$ & $\mathbf{95.24\%}$ & $\mathbf{4.64\%}$ \\
    \bottomrule
  \end{tabular}}
\end{table}

\subsection{Sensitivity to Per-Agent Waiting Time Limit
\texorpdfstring{$T_{\mathrm{hold}}$}{T\_hold}}
\label{app:thold_sensitivity}

\begin{figure}[!t]
  \centering
  \includegraphics[width=0.86\textwidth]{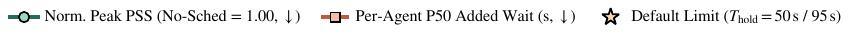}\\[-1pt]
  \begin{subfigure}[b]{0.49\textwidth}
    \centering
    \includegraphics[width=\linewidth]{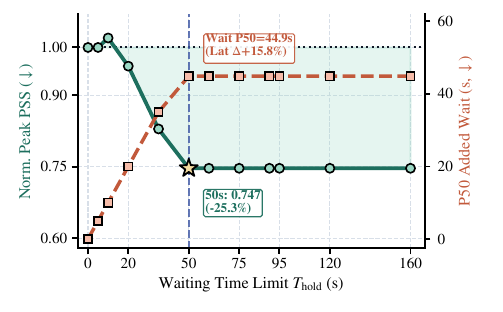}
    \vspace{-0.45cm}
    \caption{Qwen3-30B, Synchronized Wave ($N=512$)}
    \label{fig:app_thold_qw}
  \end{subfigure}\hfill
  \begin{subfigure}[b]{0.49\textwidth}
    \centering
    \includegraphics[width=\linewidth]{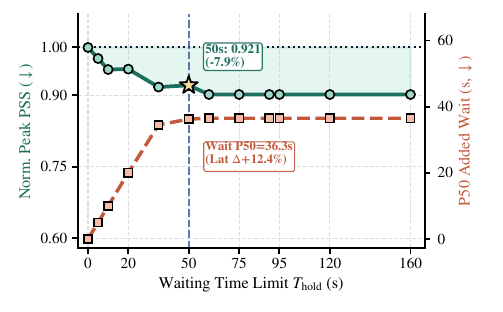}
    \vspace{-0.45cm}
    \caption{Qwen3-30B, Poisson Mix ($N=512$)}
    \label{fig:app_thold_qm}
  \end{subfigure}\\[4pt]
  \begin{subfigure}[b]{0.49\textwidth}
    \centering
    \includegraphics[width=\linewidth]{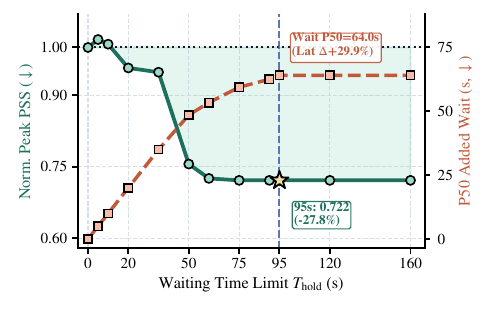}
    \vspace{-0.45cm}
    \caption{DeepSeek-V4.1-flash, Synchronized Wave ($N=512$)}
    \label{fig:app_thold_dw}
  \end{subfigure}\hfill
  \begin{subfigure}[b]{0.49\textwidth}
    \centering
    \includegraphics[width=\linewidth]{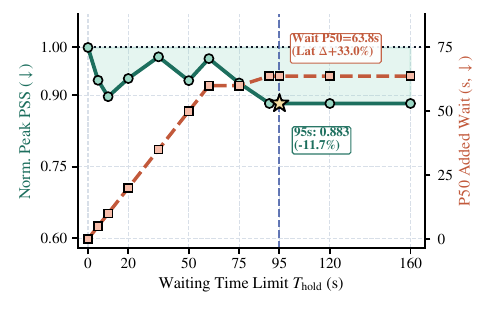}
    \vspace{-0.45cm}
    \caption{DeepSeek-V4.1-flash, Poisson Mix ($N=512$)}
    \label{fig:app_thold_dm}
  \end{subfigure}
  \vspace{-2pt}
  \caption{%
    Normalized peak PSS (No-Sched $= 1.00$, left axis) and median
    per-agent waiting time (right axis) across $T_{\mathrm{hold}}$
    at $N=512$. Dashed lines and stars mark the default limits
    ($50\,\mathrm{s}$ for Qwen3-30B; $95\,\mathrm{s}$ for DeepSeek-V4.1-flash).
  }
  \label{fig:app_thold_sweep}
\end{figure}

\begin{figure}[!t]
  \centering
  \begin{subfigure}[b]{0.49\textwidth}
    \centering
    \includegraphics[width=\linewidth]{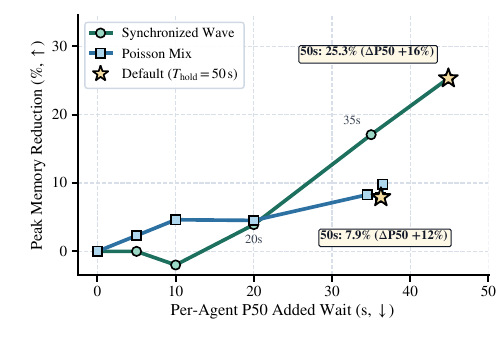}
    \vspace{-0.45cm}
    \caption{Qwen3-30B ($N=512$)}
    \label{fig:app_thold_pareto_q}
  \end{subfigure}\hfill
  \begin{subfigure}[b]{0.49\textwidth}
    \centering
    \includegraphics[width=\linewidth]{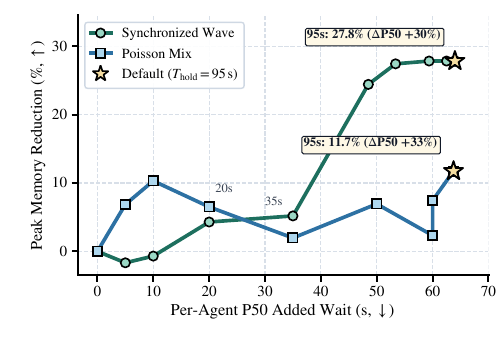}
    \vspace{-0.45cm}
    \caption{DeepSeek-V4.1-flash ($N=512$)}
    \label{fig:app_thold_pareto_d}
  \end{subfigure}
  \vspace{-2pt}
  \caption{%
    Trade-off between aggregate peak memory reduction and median
    per-agent waiting time across $T_{\mathrm{hold}} \in [0, 160]\,\mathrm{s}$
    at $N=512$ concurrency. Stars indicate the default limit
    ($T_{\mathrm{hold}} = 50\,\mathrm{s}$ for Qwen3-30B and
    $95\,\mathrm{s}$ for DeepSeek-V4.1-flash).
  }
  \label{fig:app_thold_pareto}
\end{figure}

As shown in \cref{fig:app_thold_sweep,fig:app_thold_pareto},
overly restrictive waiting limits substantially reduce the
effectiveness of peak shifting.
With $T_{\mathrm{hold}}\leq20\,\mathrm{s}$, agents in synchronized
waves often exhaust their waiting allowance during the initial
tool calls and resume nearly simultaneously, resulting in memory
peaks comparable to those of No-Sched.

Increasing $T_{\mathrm{hold}}$ provides greater flexibility to
stagger memory bursts at the cost of additional waiting time.
On Qwen3-30B, peak reduction and median waiting time stabilize
at $50$--$60\,\mathrm{s}$, whereas DeepSeek-V4.1-flash benefits
from longer waiting limits of $75$--$95\,\mathrm{s}$ due to
its longer execution trajectories.
Further increasing $T_{\mathrm{hold}}$ beyond these ranges yields
no additional peak reduction across all four workloads.

We set $T_{\mathrm{hold}}=50\,\mathrm{s}$ for Qwen3-30B and
$T_{\mathrm{hold}}=95\,\mathrm{s}$ for DeepSeek-V4.1-flash.
Under these settings, \sys{} achieves peak memory reductions
of $25.3\%$ and $27.8\%$ on Wave-512, respectively.

\subsection{Component Ablations}
\label{app:ablation_full}

We extend the layer ablations in \cref{tab:ablation} by isolating
the effects of numerical feature encoding and individual runtime
updates. For each backbone, we evaluate all variants on the same
eight workloads with fixed scheduling parameters.

\textbf{Pre-Execution Prediction and Admission.}
As shown in \cref{tab:ablation_full,tab:dpsk_ablation_full}, removing
Layer~1 causes the largest drop in mean peak reduction on both
backbones, exceeding $24$ percentage points in each case.
Without pre-execution prediction, the scheduler may detect a burst
only after the tool has allocated too much memory for effective
suspension. Encoding measurements as text or replacing missing
observations with zeros also reduces the benefit of prediction.

Layer~2 uses these predictions to estimate how much additional
memory each admission would require. Without this coordination,
bursts are more likely to overlap, and mean peak reduction falls
by $5.57$ percentage points on Qwen3-30B and $7.37$ points on
DeepSeek-V4.1-flash.

\textbf{Runtime Reservation Refinement.}
As shown in \cref{tab:ablation_full,tab:dpsk_ablation_full},
Layer~3 improves mean peak memory reduction by $2.96$ and $6.52$
percentage points on Qwen3-30B and DeepSeek-V4.1-flash, respectively.
On Qwen3-30B, Layer~3 also reduces median waiting time, whereas
on DeepSeek-V4.1-flash, the greater peak reduction comes at the
cost of increasing P90 latency overhead from $2.28\%$ to $5.33\%$.
This trade-off arises because increasing reservations in response
to unexpected memory growth can delay subsequent admissions.

The individual ablations further highlight the importance of
controlling reservation duration.
On Qwen3-30B, disabling post-burst release causes the largest
decline in mean peak reduction among individual Layer~3 mechanisms
and increases median waiting time from $27.56$ to $35.33\,\mathrm{s}$,
as capacity remains reserved after memory demand subsides.
Conversely, prematurely releasing reservations can allow subsequent
bursts to overlap with ongoing ones.
On DeepSeek-V4.1-flash Wave-512, disabling reservation hold reduces
peak memory reduction from $27.83\%$ to $4.09\%$.

\begin{table}[!t]
  \caption{%
    Component ablations on Qwen3-30B. M and W denote Poisson Mix
    and Synchronized Wave, respectively, followed by the agent count.
    Peak reductions (\%) are relative to No-Sched. $\Delta$ is the
    change in mean peak reduction relative to the full system in
    percentage points. P50 Wait denotes median waiting time.
    The last two columns report increases in P90 task latency and
    batch makespan relative to No-Sched.
    Mix-64 uses seed $64104$.
  }
  \label{tab:ablation_full}
  \vskip 0.05in
  \centering
  \setlength{\tabcolsep}{3.5pt}
  \renewcommand{\arraystretch}{1.10}
  \resizebox{\textwidth}{!}{%
  \begin{tabular}{@{}ll*{13}{r}@{}}
    \toprule
    & & \multicolumn{9}{c}{Peak memory reduction (\%)}
      & & & \multicolumn{2}{c}{Increase} \\
    \cmidrule(lr){3-11}\cmidrule(lr){14-15}
    Layer & Variant & M16 & M32 & M64 & M128 & W64 & W128 & W256 & W512
      & Mean & $\Delta$ & P50 Wait & P90 Lat. & Makespan \\
    \midrule
    Full & \sys{}
      & 33.11 & 21.08 & 27.14 & 32.26 & 19.42 & 41.56 & 25.40 & 25.30
      & \textbf{28.16} & --- & $27.56\,\mathrm{s}$ & +1.72\% & +0.60\% \\
    \midrule
    \multirow{3}{*}{L1} & w/o prediction
      & 29.15 & 0.00 & $-1.85$ & 1.29 & $-12.05$ & 9.87 & 3.06 & 0.62
      & 3.76 & $-24.40$ & $0.00\,\mathrm{s}$ & +0.00\% & +0.14\% \\
     & \texttt{UnifiedText}
      & 32.70 & 22.41 & 22.23 & 21.27 & $-2.39$ & 12.33 & 20.06 & 17.71
      & 18.29 & $-9.87$ & $30.39\,\mathrm{s}$ & +2.92\% & +3.81\% \\
     & \texttt{Zero-Fill}
      & 25.80 & 22.25 & 19.87 & 23.48 & 9.21 & 31.13 & 18.27 & 22.16
      & 21.52 & $-6.64$ & $34.48\,\mathrm{s}$ & +3.55\% & +4.20\% \\
    \midrule
    L2 & w/o adaptive scheduling
      & 31.44 & 9.31 & 27.75 & 29.79 & 12.64 & 26.14 & 23.44 & 20.20
      & 22.59 & $-5.57$ & $17.62\,\mathrm{s}$ & +1.58\% & +0.35\% \\
    \midrule
    \multirow{5}{*}{L3} & w/o runtime refinement
      & 21.67 & 15.29 & 28.92 & 24.38 & 21.87 & 38.13 & 24.32 & 27.06
      & 25.20 & $-2.96$ & $32.05\,\mathrm{s}$ & +2.37\% & +0.13\% \\
     & w/o rapid growth adjustment
      & 33.11 & 21.08 & 27.14 & 30.87 & 19.42 & 41.56 & 25.23 & 25.41
      & 27.98 & $-0.18$ & $26.62\,\mathrm{s}$ & +1.72\% & +0.60\% \\
     & w/o peak exceedance update
      & 25.64 & 22.08 & 27.14 & 32.26 & 23.62 & 42.81 & 23.85 & 25.64
      & 27.88 & $-0.28$ & $26.59\,\mathrm{s}$ & +1.71\% & +0.47\% \\
     & w/o post-burst release
      & 26.21 & 16.03 & 24.78 & 28.68 & 21.48 & 44.46 & 25.07 & 22.43
      & 26.14 & $-2.02$ & $35.33\,\mathrm{s}$ & +2.50\% & +1.12\% \\
     & w/o reservation hold
      & 32.19 & 18.56 & 27.14 & 32.26 & 21.48 & 42.44 & 25.29 & 25.21
      & 28.07 & $-0.09$ & $27.50\,\mathrm{s}$ & +1.64\% & +0.56\% \\
    \bottomrule
  \end{tabular}}
\end{table}

\begin{table}[!t]
  \caption{%
    Component ablations on DeepSeek-V4.1-flash using the same
    workloads and metrics as in \cref{tab:ablation_full}.
  }
  \label{tab:dpsk_ablation_full}
  \vskip 0.05in
  \centering
  \setlength{\tabcolsep}{3.5pt}
  \renewcommand{\arraystretch}{1.10}
  \resizebox{\textwidth}{!}{%
  \begin{tabular}{@{}ll*{13}{r}@{}}
    \toprule
    & & \multicolumn{9}{c}{Peak memory reduction (\%)}
      & & & \multicolumn{2}{c}{Increase} \\
    \cmidrule(lr){3-11}\cmidrule(lr){14-15}
    Layer & Variant & M16 & M32 & M64 & M128 & W64 & W128 & W256 & W512
      & Mean & $\Delta$ & P50 Wait & P90 Lat. & Makespan \\
    \midrule
    Full & \sys{}
      & 34.80 & 22.28 & 26.19 & 24.27 & 25.86 & 25.30 & 28.91 & 27.83
      & \textbf{26.93} & --- & $56.66\,\mathrm{s}$ & +5.33\% & +0.89\% \\
    \midrule
    \multirow{3}{*}{L1} & w/o prediction
      & 15.39 & 1.03 & $-3.78$ & 19.31 & $-1.51$ & 2.89 & $-8.80$ & -13.10
      & 1.43 & $-25.50$ & $0.00\,\mathrm{s}$ & +0.00\% & +0.04\% \\
     & \texttt{UnifiedText}
      & 29.40 & 13.65 & 0.58 & $-3.72$ & 9.80 & 11.08 & 22.63 & 12.89
      & 12.04 & $-14.89$ & $56.98\,\mathrm{s}$ & +3.85\% & +1.03\% \\
     & \texttt{Zero-Fill}
      & 27.76 & $-3.34$ & 9.43 & $-20.18$ & 28.88 & 19.29 & 29.59 & 20.76
      & 14.02 & $-12.91$ & $49.83\,\mathrm{s}$ & +4.14\% & +0.47\% \\
    \midrule
    L2 & w/o adaptive scheduling
      & 23.74 & 13.97 & 25.52 & 24.68 & 16.80 & 12.75 & 21.51 & 17.54
      & 19.56 & $-7.37$ & $64.27\,\mathrm{s}$ & +5.92\% & +0.93\% \\
    \midrule
    \multirow{5}{*}{L3} & w/o runtime refinement
      & 29.64 & 13.13 & 15.03 & 7.77 & 25.83 & 24.33 & 22.99 & 24.52
      & 20.41 & $-6.52$ & $34.83\,\mathrm{s}$ & +2.28\% & +0.02\% \\
     & w/o rapid growth adjustment
      & 25.74 & 7.96 & 21.41 & 13.47 & 21.27 & 25.51 & 29.05 & 24.90
      & 21.16 & $-5.77$ & $55.88\,\mathrm{s}$ & +5.41\% & +0.96\% \\
     & w/o peak exceedance update
      & 26.02 & 15.58 & 25.83 & 18.53 & 11.41 & 25.33 & 20.96 & 10.57
      & 19.28 & $-7.65$ & $48.20\,\mathrm{s}$ & +4.34\% & +0.59\% \\
     & w/o post-burst release
      & 26.38 & $-11.43$ & 19.52 & 22.39 & 20.15 & 26.65 & 26.05 & 27.51
      & 19.65 & $-7.28$ & $67.22\,\mathrm{s}$ & +6.74\% & +1.24\% \\
     & w/o reservation hold
      & 27.16 & 11.87 & 13.68 & 14.69 & 8.65 & 25.28 & 14.95 & 4.09
      & 15.05 & $-11.88$ & $40.73\,\mathrm{s}$ & +2.84\% & +0.16\% \\
    \bottomrule
  \end{tabular}}
\end{table}
\subsection{Latency Analysis}
\label{app:latency}
\label{app:mix64}
\label{app:toolsched_audit}

\begin{figure}[!t]
  \centering
  \includegraphics[width=0.98\textwidth]{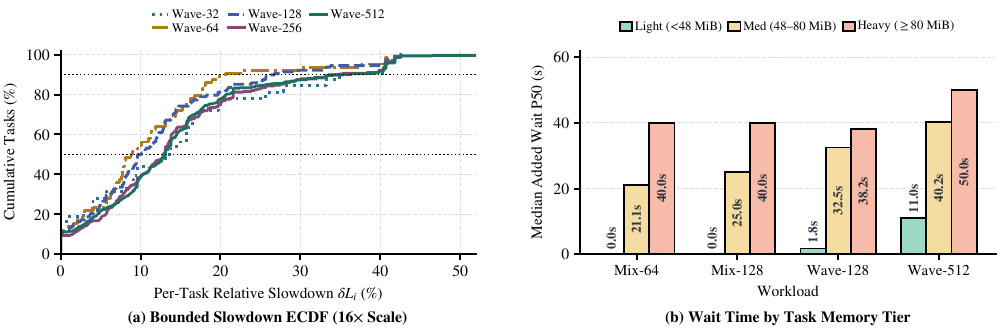}
  \caption{%
    Task latency distributions and median additional waiting time
    across different memory ranges on Qwen3-30B.
  }
  \label{fig:app_latency}
\end{figure}

\textbf{Per-Task Latency Analysis.}
To understand how scheduling delays are distributed across tasks,
\cref{fig:app_latency} reports the empirical cumulative distribution
functions (ECDFs) of task latency increases and the median additional
waiting time across different memory ranges.
Scheduling delays are concentrated among tasks with higher memory
demand, while tasks consuming less than $48\,\mathrm{MiB}$ incur
a median additional waiting time of $0.0\,\mathrm{s}$ under
Asynchronous Poisson Mix.
This result reflects the selective suspension mechanism of Layer~2,
which allows calls with limited potential for memory savings to
proceed immediately.

\textbf{Analysis of ToolSched's Peak Memory Reduction.}
To investigate why ToolSched occasionally increases peak memory
relative to No-Sched, we examine its memory estimation and admission
decisions on Qwen3-30B.

ToolSched calibrates agent-declared memory estimates using a sliding
geometric mean of historical prediction errors.
Under high concurrency, frequent lightweight commands can dominate
the calibration window, leading to substantial underestimation of
subsequent memory-intensive calls.
On Wave-256 and Wave-512, lightweight commands fill the $256$-call
window within $8$--$11\,\mathrm{s}$, reducing the calibration factor
to $0.15$--$0.24$.
Consequently, ToolSched may admit multiple memory-intensive calls
whose combined demand exceeds the available capacity.

This problem is further exacerbated by incomplete accounting of
memory retained by waiting containers.
Moreover, delayed admissions can cause previously separated bursts
to overlap, increasing peak memory by $2.8\%$ on Wave-256 and
$15.1\%$ on Mix-128.
Although ToolSched can recover individual calls through rollback,
such recovery cannot prevent aggregate memory peaks that have
already occurred.
\sys{} mitigates these issues by predicting memory demand for each
call individually and explicitly accounting for retained memory
in admission decisions.

\textbf{Sensitivity to Workload Sampling.}
We further examine the sensitivity of peak reduction to workload
sampling on Qwen3-30B Mix-64.
With seed $64219$, used in \cref{fig:overall}, \sys{} reduces peak
memory by $24.72\%$.
With seed $64104$, used in \cref{tab:ablation_full,tab:ablation},
the corresponding reductions are $27.14\%$ and $25.87\%$.
The small variation in peak reduction achieved by \sys{} suggests
its robustness to changes in workload composition.

\textbf{Impact of Waiting-Time Constraints on ToolSched.}
To examine the trade-off between peak memory reduction and latency,
we evaluate ToolSched under different waiting-time constraints on
DeepSeek-V4.1-flash Wave-512.

\begin{figure}[!t]
  \centering
  \includegraphics[width=0.98\textwidth]{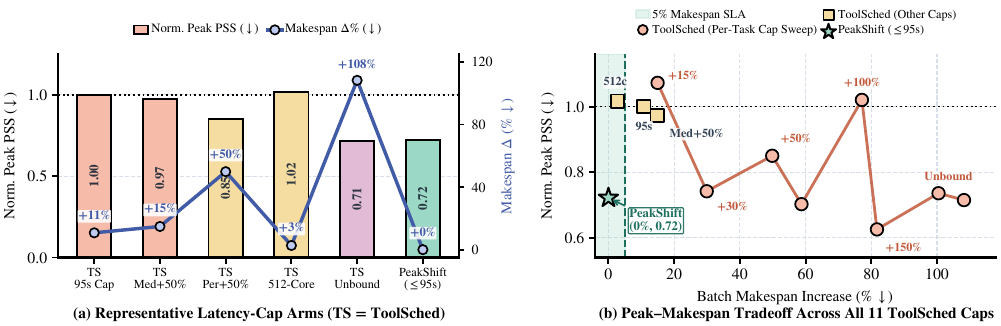}
  \caption{%
    Impact of waiting-time constraints on DeepSeek-V4.1-flash
    Wave-512. (a) Comparison of \sys{} with representative
    ToolSched configurations. (b) Trade-off between peak memory
    reduction and batch makespan across all $11$ ToolSched
    configurations under the $5\%$ makespan SLA.
  }
  \label{fig:app_dpsk_cap}
\end{figure}

As shown in \cref{fig:app_dpsk_cap}, without a waiting-time limit,
ToolSched increases batch makespan by $108\%$, with every task
experiencing a latency increase exceeding $50\%$.
Maintaining peak memory reservations throughout tool execution
prevents timely admission of waiting calls, substantially reducing
effective concurrency.

Imposing a $50\%$ per-task latency cap allows ToolSched to reduce
peak memory by $15.0\%$ but still increases batch makespan by
$50\%$, exceeding the prescribed $5\%$ SLA.
In comparison, \sys{} achieves a $27.8\%$ peak reduction without
increasing batch makespan.
By dynamically adjusting memory reservations, \sys{} separates
memory-intensive phases while allowing other tool calls to
proceed as capacity becomes available.

\section{Time-Sensitive Tool Calls and Peak Reduction}
\label{app:time_sensitive}

Delaying or suspending a time-sensitive tool call can alter its outcome.
In \cref{alg:peakshift}, Layer~2 therefore assigns these calls
directly to the running set $\mathcal{R}$.
To assess how this constraint affects the scope for peak reduction,
we examine how often time-sensitive calls occur and how much they
contribute to memory bursts.

\subsection{Identifying Time-Sensitive Calls}

We classify calls by how a delay can affect execution.
Suspension can disrupt an interactive session (C1), such as a debugger
or a virtual machine console. Delaying a query to a local service or
process (C2) can change the state it observes, while suspending an
external network request (C3) can cause it to time out.

A delay can also affect a command that enforces its own timeout (C4)
or measures elapsed time (C5). We exclude caller-side timeouts that
start only upon admission because time spent in the queue does not
count toward these limits. Since categories can overlap, we count
each call only once in the union of C1--C5.

\begin{table}[t]
  \caption{%
    Frequency and peak memory distribution of time-sensitive tool calls.
    \textit{Calls (Share)} reports the number of calls in each category
    and their proportion among all calls for the corresponding backbone.
    \textit{Within Category} reports the fraction of windows in each
    category whose peak PSS falls below the specified threshold.
    \textit{All Windows} reports the fraction of all windows belonging
    to the category with peak PSS of at least $128\,\mathrm{MiB}$,
    with absolute counts in parentheses.
    All memory thresholds are expressed in MiB.
  }
  \label{tab:time_sensitive}
  \vskip 0.05in
  \centering
  \small
  \renewcommand{\arraystretch}{1.08}
  \begin{tabular*}{\textwidth}{@{\extracolsep{\fill}}llcccc@{}}
    \toprule
    \multirow{2}{*}{Backbone}
      & \multirow{2}{*}{Category}
      & \multirow{2}{*}{Calls (Share)}
      & \multicolumn{2}{c}{Within Category}
      & All Windows \\
    \cmidrule(lr){4-5}\cmidrule(lr){6-6}
      & & & $<48$ & $<80$ & Joint $\geq128$ \\
    \midrule
    \multirow{6}{*}{Qwen3-30B}
      & C1 & $78$ ($0.50\%$)
      & $32.05\%$ & $32.05\%$ & $0.329\%$ ($51$) \\
      & C2 & $14$ ($0.09\%$)
      & $21.43\%$ & $57.14\%$ & $0.019\%$ ($3$) \\
      & C3 & $165$ ($1.07\%$)
      & $96.36\%$ & $98.79\%$ & $0.000\%$ ($0$) \\
      & C4 & $23$ ($0.15\%$)
      & $34.78\%$ & $34.78\%$ & $0.097\%$ ($15$) \\
      & C5 & $4$ ($0.03\%$)
      & $50.00\%$ & $50.00\%$ & $0.013\%$ ($2$) \\
      & Union & $269$ ($1.74\%$)
      & $72.86\%$ & $76.21\%$ & $0.368\%$ ($57$) \\
    \midrule
    \multirow{6}{*}{DeepSeek-V4.1-flash}
      & C1 & $22$ ($0.29\%$)
      & $40.91\%$ & $54.55\%$ & $0.135\%$ ($9$) \\
      & C2 & $14$ ($0.19\%$)
      & $71.43\%$ & $85.71\%$ & $0.030\%$ ($2$) \\
      & C3 & $240$ ($3.21\%$)
      & $99.16\%$ & $100.00\%$ & $0.000\%$ ($0$) \\
      & C4 & $181$ ($2.42\%$)
      & $80.45\%$ & $82.68\%$ & $0.271\%$ ($18$) \\
      & C5 & $25$ ($0.33\%$)
      & $96.00\%$ & $96.00\%$ & $0.015\%$ ($1$) \\
      & Union & $401$ ($5.36\%$)
      & $87.19\%$ & $89.45\%$ & $0.421\%$ ($28$) \\
    \midrule
    \textbf{Combined} & \textbf{Union}
      & $\mathbf{670}$ ($\mathbf{2.92\%}$)
      & $\mathbf{81.41\%}$ & $\mathbf{84.11\%}$
      & $\mathbf{0.384\%}$ ($\mathbf{85}$) \\
    \bottomrule
  \end{tabular*}
\end{table}

\begin{figure}[!t]
  \centering
  \begin{subfigure}[b]{0.328\textwidth}
    \centering
    \includegraphics[width=\linewidth]{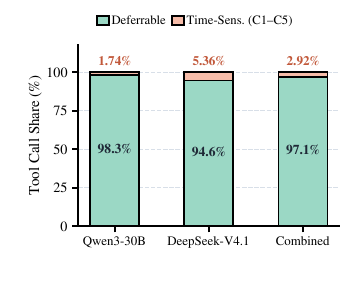}
    \vspace{-0.48cm}
    \caption{Time-sensitive share}
    \label{fig:app_ts_share}
  \end{subfigure}\hfill
  \begin{subfigure}[b]{0.328\textwidth}
    \centering
    \includegraphics[width=\linewidth]{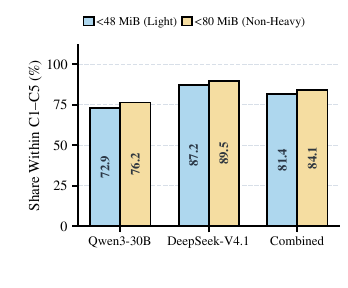}
    \vspace{-0.48cm}
    \caption{Lightweight dominance in C1--C5}
    \label{fig:app_ts_light}
  \end{subfigure}\hfill
  \begin{subfigure}[b]{0.328\textwidth}
    \centering
    \includegraphics[width=\linewidth]{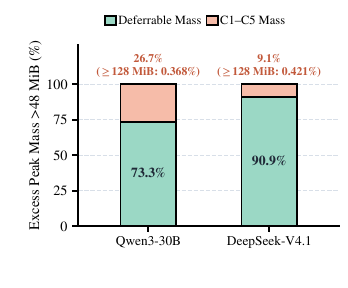}
    \vspace{-0.48cm}
    \caption{Shavable memory mass}
    \label{fig:app_ts_mass}
  \end{subfigure}
  \vspace{-2pt}
  \caption{%
    (a) Frequency of time-sensitive calls.
    (b) Peak memory distribution of these calls.
    (c) Contribution of deferrable calls to peak memory demand
    above $48\,\mathrm{MiB}$.}
  \label{fig:app_time_sensitive}
\end{figure}

\subsection{Frequency and Memory Demand}

We measure call frequency across $22{,}971$ tool calls and peak
Execution-Process PSS across $22{,}141$ decision windows from traces based on Qwen3-30B and DeepSeek-V4.1-flash.
As shown in \cref{fig:app_time_sensitive}(a)--(b), time-sensitive
calls account for $2.92\%$ of all calls, and $81.41\%$ of their
windows have a peak PSS below $48\,\mathrm{MiB}$.
External network requests are the most common category on both
backbones, yet none reach $128\,\mathrm{MiB}$.
Across all five categories, time-sensitive calls with peaks of at
least $128\,\mathrm{MiB}$ account for only $0.38\%$ of all windows, as shown in
\cref{tab:time_sensitive}.

Even infrequent bursts can account for substantial memory demand.
To capture their magnitude, we sum the amount by which each observed
peak exceeds $48\,\mathrm{MiB}$, counting smaller peaks as zero.
As shown in \cref{fig:app_time_sensitive}(c), deferrable calls account
for $73.33\%$ of this sum on Qwen3-30B and $90.88\%$ on
DeepSeek-V4.1-flash ($80.59\%$ combined).
Thus, most of the excess memory demand comes from calls that
remain eligible for deferral under the time-sensitivity constraint.
In closed-loop replay across all $20$ main evaluation workloads
(\cref{fig:overall}), directly bypassing time-sensitive calls with zero
suspension delay achieves an average peak memory reduction of $24.6\%$, compared
with $25.8\%$ when they are treated as deferrable---a negligible average
difference of $1.2$ percentage points that retains $95.3\%$ of the
overall peak reduction.

\end{document}